\documentclass[11pt,a4paper,onecolumn, unpublished]{quantumarticle}
\pdfoutput=1 
\usepackage[T1]{fontenc}

\usepackage{tikz}
\usetikzlibrary{positioning}
\usetikzlibrary{calc}
\usetikzlibrary{arrows}
\usepackage{mdwlist}
\usepackage{mathtools}
\usepackage{physics}
\usepackage{array}
\usepackage[numbers, sort&compress]{natbib}
\usetikzlibrary{decorations.pathmorphing}
\usepackage{mathrsfs}
\usepackage{amssymb}

\tikzset{snake it/.style={decorate, decoration=snake}}

\usetikzlibrary{decorations.pathreplacing,decorations.markings}
\tikzset{late arrow/.style={postaction={decorate},
  decoration={markings,mark=at position 0.85 with {\arrow{stealth}}}}}

\usepackage[dvipsnames]{xcolor}
\usepackage[colorlinks=true,
            linkcolor=blue,
            citecolor=blue,
            urlcolor=blue]{hyperref}
\usepackage[capitalize,nameinlink]{cleveref}
\usepackage{float}		
\usepackage{graphicx}		
\usepackage{subcaption}

\tikzset{
    >=stealth',
    punkt/.style={
           rectangle,
           rounded corners,
           draw=black, very thick,
           text width=6.5em,
           minimum height=2em,
           text centered},
    pil/.style={
           ->,
           thick,
           shorten <=2pt,
           shorten >=2pt,},
  on each segment/.style={
    decorate,
    decoration={
      show path construction,
      moveto code={},
      lineto code={
        \path [#1]
        (\tikzinputsegmentfirst) -- (\tikzinputsegmentlast);
      },
      curveto code={
        \path [#1] (\tikzinputsegmentfirst)
        .. controls
        (\tikzinputsegmentsupporta) and (\tikzinputsegmentsupportb)
        ..
        (\tikzinputsegmentlast);
      },
      closepath code={
        \path [#1]
        (\tikzinputsegmentfirst) -- (\tikzinputsegmentlast);
      },
    },
  },
  mid arrow/.style={postaction={decorate,decoration={
        markings,
        mark=at position .5 with {\arrow[#1]{stealth'}}
      }}}
}

\newcommand{\CDS}{\textnormal{CDS}}
\newcommand{\CDQS}{\textnormal{CDQS}}

\newtheorem{theorem}{Theorem}

\newtheorem{corollary}[theorem]{Corollary}

\newtheorem{definition}[theorem]{Definition}

\newtheorem{lemma}[theorem]{Lemma}

\newtheorem{protocol}[theorem]{Protocol}
\newtheorem{subroutine}[theorem]{Subroutine}
\newenvironment{proof}[1][Proof]{\noindent\textbf{#1.}}{\ \rule{0.5em}{0.5em}}

\usepackage{thmtools}

\begin{document} 

\title{Conditional disclosure of secrets with polynomial randomness and quantum communication}

\author[1,2]{Alex May}
\email{amay@perimeterinstitute.ca}
\orcid{0000-0002-4030-5410}

\affiliation[1]{Perimeter Institute for Theoretical Physics, Waterloo, Ontario}
\affiliation[2]{Institute for Quantum Computing, Waterloo, Ontario}

\begin{abstract}
In the conditional disclosure of secrets (CDS) setting, two players, Alice and Bob, jointly control the disclosure of a secret to a third party, the referee, without communicating directly with one another. 
Instead, the two parties use single messages sent to the referee along with shared correlation. 
In this article, we give an exposition of a recent AI-driven breakthrough showing that every function can be implemented in the CDS model using polynomial-sized quantum messages and polynomial-size shared classical randomness. 
This gives a super-polynomial improvement over all known classical strategies, even for worst-case functions. 
In the closely related setting of $f$-routing, this implies a new $f$-routing protocol with polynomial quantum communication and polynomial entanglement. 
Via a standard construction, the new CDS protocol also implies the existence of efficient constructions of secret sharing schemes with forbidden-graph access structures, when using quantum shares. 
This gives the first class of secret sharing schemes where using quantum shares asymptotically reduces share size compared to classical resources, at least compared to all known classical constructions. 
\end{abstract}

\maketitle

\tableofcontents

\section{Introduction} 

\begin{figure*}
    \centering
    \begin{subfigure}{0.45\textwidth}
    \centering
    \begin{tikzpicture}[scale=0.4]
    
    \draw[thick] (-5,-5) -- (-5,-3) -- (-3,-3) -- (-3,-5) -- (-5,-5);
    
    \draw[thick] (5,-5) -- (5,-3) -- (3,-3) -- (3,-5) -- (5,-5);
    
    \draw[thick] (5,5) -- (5,3) -- (3,3) -- (3,5) -- (5,5);
    
    \draw[thick, mid arrow] (4,-3) -- (4.5,3);
    
    \draw[thick, mid arrow] (-4,-3) to [out=90,in=-90] (3.5,3);
    
    \draw[thick,dashed] (-3.5,-5.5) -- (3.5,-5.5);
    \draw[black] plot [mark=*, mark size=3] coordinates{(-3.5,-5.5)};
    \draw[black] plot [mark=*, mark size=3] coordinates{(3.5,-5.5)};
    \node[below] at (0,-5.5) {$r$};
    
    \draw[thick] (-4.5,-6) -- (-4.5,-5);
    \node[below] at (-4.5,-6) {$x,b$};
    
    \draw[thick] (4.5,-6) -- (4.5,-5);
    \node[below] at (4.5,-6) {$y$};

    \node[left] at (0,1) {$m_0$};
    \node[right] at (4.5,0) {$m_1$};
    
    \draw[thick] (4,5) -- (4,6);
    \node[above] at (4,6) {$b$ iff $f(x,y)=1$};
    
    \end{tikzpicture}
    \caption{}
    \label{fig:CDS}
    \end{subfigure}
    \hfill
    \begin{subfigure}{0.45\textwidth}
    \centering
    \begin{tikzpicture}[scale=0.4]
    
    \draw[thick] (-5,-5) -- (-5,-3) -- (-3,-3) -- (-3,-5) -- (-5,-5);
    
    \draw[thick] (5,-5) -- (5,-3) -- (3,-3) -- (3,-5) -- (5,-5);
    
    \draw[thick] (5,5) -- (5,3) -- (3,3) -- (3,5) -- (5,5);
    
    \draw[thick, mid arrow] (4,-3) -- (4.5,3);
    
    \draw[thick, mid arrow] (-4,-3) to [out=90,in=-90] (3.5,3);
    
    \draw[thick] (-3.5,-5) to [out=-90,in=-90] (3.5,-5);
    \draw[black] plot [mark=*, mark size=3] coordinates{(0,-7.05)};

    \node[left] at (0,1) {$M_0$};
    \node[right] at (4.5,0) {$M_1$};
    
    \draw[thick] (-4.5,-6) -- (-4.5,-5);
    \node[below] at (-4.5,-6) {$x, Q$};
    
    \draw[thick] (4.5,-6) -- (4.5,-5);
    \node[below] at (4.5,-6) {$y$};
    
    \draw[thick] (4,5) -- (4,6);
    \node[above] at (4,6) {Q iff $f(x,y)=1$};
    
    \end{tikzpicture}
    \caption{}
    \label{fig:CDQS}
    \end{subfigure}
    \caption{(a) A classical CDS protocol. Alice, on the lower left holds input $x\in \{0,1\}^n$ and a secret $b$ from alphabet $B$ (usually one bit). Bob, on the lower right, holds input $y\in \{0,1\}^n$. Alice and Bob can share a random string $r$. The referee, top right, holds $x$ and $y$. Alice sends a message $m_0(x,b,r)$ to the referee; Bob sends a message $m_1(y,r)$. The referee should learn $b$ iff $f(x,y)=1$ for some agreed on choice of Boolean function $f$. (b) A quantum CDS protocol. The communication pattern is as in CDS. The secret $Q$ can be classical or quantum. Alice and Bob can share a (possibly entangled) quantum state, and send quantum messages to the referee. The referee should be able to recover $Q$ iff $f(x,y)=1$.} 
    \label{fig:CDSandCDQS}
\end{figure*}
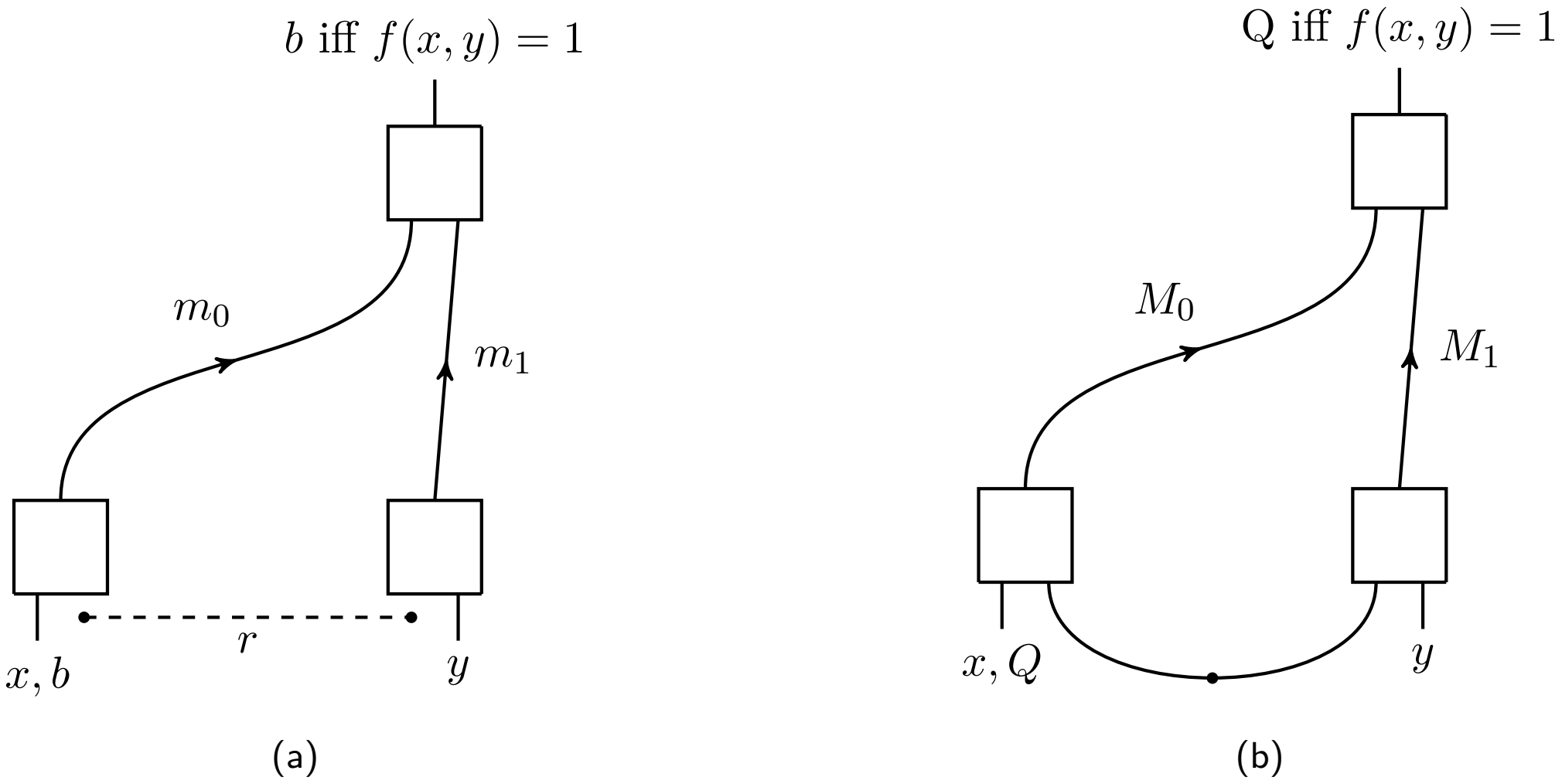

The conditional disclosure of secrets (CDS) setting involves three players; Alice, Bob and the referee.
Alice holds $x\in\{0,1\}^n$ and a secret $b\in\{0,1\}$, and Bob holds $y\in\{0,1\}^n$.
Alice and Bob are not able to communicate directly.
A CDS protocol allows Alice and Bob to reveal the secret to the referee conditional on a function $f(x,y)$.  
While they cannot communicate, Alice and Bob can share correlation with one another and each send a message to the referee. 
A CDS protocol is illustrated in figure \ref{fig:CDSandCDQS}. 
CDS was first studied in the context of private information retrieval (PIR) \cite{GERTNER2000592}, where a CDS scheme for the equality function worked as a building block for their PIR construction. 
Since then, CDS has found a number of applications, including in attribute based encryption \cite{gay2015communication} and in the construction of secret sharing schemes \cite{liu2018breaking,liu2018towards}. 
As well, CDS protocols upper bound various measures of communication complexity \cite{applebaum2021placing}. 

Recently, CDS with quantum resources has been studied \cite{allerstorfer2023relating}.
In quantum CDS, we allow Alice and Bob to use quantum resources: shared entanglement held between Alice and Bob, and/or quantum communication sent from the players to the referee.
In \cite{asadi2025conditional}, a number of basic properties and lower bounds on quantum CDS based on communication complexity were established, and in \cite{girish2025comparing} some examples of quantum advantage in the context of CDS were found.

In both the classical and quantum cases, the cost of CDS has remained unclear. 
For worst-case functions, the strongest known upper bound gives $2^{O(\sqrt{n\log n})}$ sized messages and randomness for functions of $2n$ bits \cite{liu2017conditional}, for both quantum and classical CDS.\footnote{The communication and randomness costs of classical CDS provide upper bounds on the communication and entanglement costs of quantum CDS \cite{allerstorfer2023relating}.}
For efficient protocols, \cite{GERTNER2000592, cree2023code} gives an upper bound based on the size of a span program computing $f$, giving efficient protocols for functions in the complexity class $\text{Mod}_p\text{L}$. 
Additionally, as observed in \cite{allerstorfer2023making}, there is an efficient scheme for at least one function believed to be outside of $\text{P}$. 
These efficient protocols all apply in the classical context, which then also upper bounds the quantum case, so these upper bounds apply to both quantum and classical CDS. 
In the quantum context, a recent result \cite{bogner2026linear} implies the existence of quantum CDS protocols for every function using linear entanglement and exponential communication. 

These observations make the expected efficiency of quantum and classical CDS unclear.
In particular, if the worst-case cost is not exponential, how low might the actual cost be?
Further, if there are some high complexity functions with efficient protocols, how large could the class of efficiently implementable functions be?
Current lower bounds are quite weak and do not help clarify these questions too much.
The relationship to communication complexity \cite{applebaum2021placing, asadi2025conditional, gay2015communication} or other techniques \cite{bogner2026robust, hasegawa2026new} can be used to give logarithmic lower bounds on CDS with errors allowed.
In the zero error case, linear lower bounds can be achieved \cite{applebaum2021placing, asadi2025rank, cryptoeprint:2026/2208}.
No super-linear lower bounds are known. 

This work presents a protocol able to implement \emph{every function} in quantum CDS using polynomial communication and polynomial-sized shared randomness. 
We call this the `signed-cycle' CDS protocol.
In fact, only Alice's message need be quantum in this protocol, while Bob only sends classical data. 
More specifically, the signed-cycle protocol is an explicit, $\epsilon$-correct and $\delta$-secure CDS protocol using $O(n^3(\log n) \frac{(\log(1/\epsilon))^2}{\delta^2})$ qubits of communication from Alice, $O(n^4(\log n) \frac{(\log(1/\epsilon))^2}{\delta^2})$ bits of communication from Bob, and $O(n^4(\log n) \frac{(\log(1/\epsilon))^2}{\delta^2})$ bits of shared randomness. 
If allowing shared entanglement rather than randomness, in addition to quantum communication, the cost becomes $O(n^4(\log n)\log(1/\nu))$ qubits of communication and a $O(n^4(\log n)\log(1/\nu))$ qubit entangled state, where $\nu=\min\{\epsilon, \delta\}$.
Meanwhile, the results presented here do not improve on the worst-case cost of classical CDS, leaving a large gap between the classical and quantum cases. 

This result has an immediate consequence in the context of secret sharing. 
In \cite{beimel2014cryptographic}, the authors show how to construct secret sharing schemes with a class of access structures known as forbidden-graph access structures using a classical CDS protocol. 
In this construction the size of the shares in the secret sharing scheme is set by the communication cost of the initial CDS protocol. 
While quantum CDS protocols using entanglement do not obviously fit into this construction, CDS schemes using quantum messages but no entanglement do. 
As a consequence, one obtains $\text{poly}(n)$ size quantum shares for arbitrary forbidden-graph secret sharing schemes on $N=2^n$ parties. 
This improves on the $2^{O(\sqrt{n\log n})}$ size shares achieved classically \cite{liu2017conditional}.
Note however that the signed-cycle construction allows small recovery errors and imperfect privacy, while the construction of \cite{liu2017conditional} is perfect. 
To our knowledge, there is no other known example of quantum secret sharing being asymptotically\footnote{Constant factor improvements are known, using essentially the superdense coding phenomenon. See e.g. \cite{gottesman2000theory}.} more efficient than classical secret sharing.

\begin{figure*}
    \centering
    \begin{subfigure}{0.45\textwidth}
    \centering
    \begin{tikzpicture}[scale=0.6]
    
    \draw[thick] (-1,-1) -- (-1,1) -- (1,1) -- (1,-1) -- (-1,-1);
    
    \draw[thick] (-3.5,-3) to [out=90,in=-90] (-0.5,-1);
    \node[below] at (-3.5,-3) {$A'$};
    \draw[thick] (3.5,-3) to [out=90,in=-90] (0.5,-1);
    \node[below] at (3.5,-3) {$B'$};
    
    \draw[thick] (0.5,1) to [out=90,in=-90] (3.5,3);
    \node[above] at (3.5,3) {$D$};
    \draw[thick] (-0.5,1) to [out=90,in=-90] (-3.5,3);
    \node[above] at (-3.5,3) {$C$};
    
    \node at (0,0) {$\mathcal{T}$};

    \node at (0,-5) {$ $};
    
    \end{tikzpicture}
    \caption{}
    \label{fig:local}
    \end{subfigure}
    \hfill
    \begin{subfigure}{0.45\textwidth}
    \centering
    \begin{tikzpicture}[scale=0.4]
    
    \draw[thick] (-5,-5) -- (-5,-3) -- (-3,-3) -- (-3,-5) -- (-5,-5);
    \node at (-4,-4) {$\mathcal{V}^L$};
    
    \draw[thick] (5,-5) -- (5,-3) -- (3,-3) -- (3,-5) -- (5,-5);
    \node at (4,-4) {$\mathcal{V}^R$};
    
    \draw[thick] (5,5) -- (5,3) -- (3,3) -- (3,5) -- (5,5);
    \node at (4,4) {$\mathcal{W}^R$};
    
    \draw[thick] (-5,5) -- (-5,3) -- (-3,3) -- (-3,5) -- (-5,5);
    \node at (-4,4) {$\mathcal{W}^L$};
    
    \draw[thick] (-4.5,-3) -- (-4.5,3);
    
    \draw[thick] (4.5,-3) -- (4.5,3);
    
    \draw[thick] (-3.5,-3) to [out=90,in=-90] (3.5,3);
    
    \draw[thick] (3.5,-3) to [out=90,in=-90] (-3.5,3);
    
    \draw[thick] (-3.5,-5) to [out=-90,in=-90] (3.5,-5);
    \draw[black] plot [mark=*, mark size=3] coordinates{(0,-7.05)};
    
    \draw[thick] (-4.5,-6) -- (-4.5,-5);
    \node[below] at (-4.5,-6) {$A'$};
    \draw[thick] (4.5,-6) -- (4.5,-5);
    \node[below] at (4.5,-6) {$B'$};
    
    \draw[thick] (4.5,5) -- (4.5,6);
    \node[above] at (-4.5,6) {$C$};
    \draw[thick] (-4.5,5) -- (-4.5,6);
    \node[above] at (4.5,6) {$D$};
    
    \end{tikzpicture}
    \caption{}
    \label{fig:non-localcomputation}
    \end{subfigure}
    \caption{Local and non-local computations. a) A channel $\mathcal{T}_{A'B'\rightarrow CD}$ is implemented by directly interacting the input systems. b) A non-local quantum computation. The goal is for the action of this circuit on the $A'B'$ systems to approximate the channel $\mathcal{T}_{A'B'\rightarrow CD}$.}
    \label{fig:non-localandlocal}
\end{figure*}
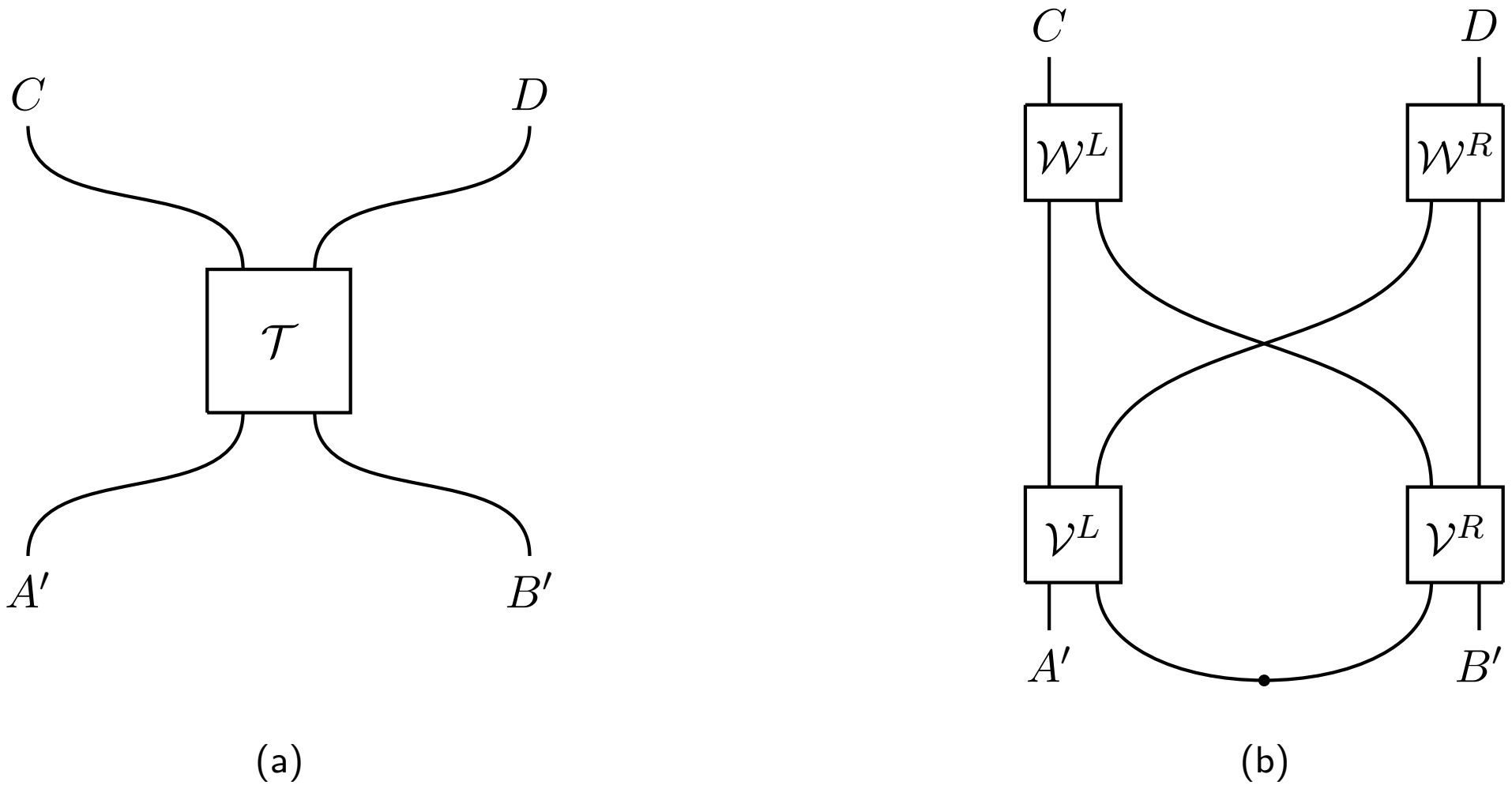 

Quantum CDS was initially motivated by an observed connection to $f$-routing, an important example of a non-local quantum computation (NLQC) \cite{may2026entanglement}, with relevance to the cryptographic setting of quantum position verification \cite{kent2006tagging, kent2011quantum, buhrman2014position}.
In non-local quantum computation (NLQC), entanglement plus a single round of communication replaces a direct interaction of two quantum systems. 
See figure \ref{fig:non-localandlocal}. 
In the case of $f$-routing \cite{kent2011quantum, buhrman2013garden}, Alice on the left begins with a small quantum system $Q$, plus a classical string $x\in\{0,1\}^n$. 
Bob on the right begins with a classical string $y\in\{0,1\}^n$. 
The goal is to bring $Q$ left if $f(x,y)=0$, or right if $f(x,y)=1$, where $f:\{0,1\}^{2n}\rightarrow \{0,1\}$ is a Boolean function known to both parties. 
In \cite{allerstorfer2023relating}, it is shown that quantum CDS protocols can be efficiently transformed into $f$-routing protocols. 
In this transformation, the randomness or entanglement cost of the CDS protocol becomes the entanglement cost of the resulting $f$-routing protocol, and the communication cost of the quantum CDS protocol becomes the communication cost of the $f$-routing protocol. 
Conversely, an $f$-routing protocol can be transformed into a quantum CDS protocol, with the resulting entanglement and communication cost of the CDS protocol being the same as the entanglement and communication in the initial $f$-routing protocol.
In a recent breakthrough, Bogner \cite{bogner2026linear} obtained linear entanglement and exponential communication $f$-routing protocols for every function, which then gives the same result for quantum CDS.  
Using the bound we present here on quantum CDS, one obtains polynomial entanglement and polynomial communication $f$-routing protocols for every function.\footnote{Note that one further difference is that \cite{bogner2026linear} achieves perfect protocols, whereas the protocol described here has error (which can be made arbitrarily small). A recent posting \cite{hexagon:2612.00364v1} suggests that the signed-cycle protocol can be made perfect.} 

In the quantum position-verification context, $f$-routing is studied in the hope that a dishonest party (who implements the NLQC) needs growing quantum resources, even while the honest party (who implements the task by bringing all the inputs together locally) needs only $O(1)$ size quantum resources. 
In the QPV context it would be similarly advantageous to consider any other task with large classical inputs and fixed size quantum inputs. 
In a recent set of results \cite{bluhm2026complexity, bluhm2026equivalence} it has been shown that many such NLQC tasks are equivalent to $f$-routing, in the sense of using similar quantum resources. 
Thus in studying $f$-routing, we are studying many of the most relevant NLQC instances simultaneously. 
The upper bound we present here shows that none of these QPV proposals can have ``strong'' security, in the sense of requiring exponential distributed resources to break. 
Instead, the best that can be hoped for is polynomial lower bounds on entanglement and communication. 
Note however that arguably this suffices: since the honest player needs only $O(1)$ quantum resources, and potentially polynomially classical resources, there remains a large gap between the honest and (known) dishonest strategies.

NLQC more broadly has a long list of applications, including in quantum gravity, cryptography, quantum position-verification, and other areas \cite{may2026entanglement}.  
In addition to its connection to QPV, $f$-routing has proven to be a simple and illustrative setting within which to begin addressing NLQC more broadly, and we can ask about the implications of the upper bound we present here for NLQC and its many applications.
Indeed this result raises significant questions about the efficiency of NLQC for generic quantum channels; indeed if all $f$-routing protocols can be efficient one might ask: why not an efficient protocol for every channel?
Note however that the situation is somewhat different for generic channels. 
While CDS had a known sub-exponential protocol for worst case functions, which was perhaps a hint that further improvements would be possible, the best upper bounds for generic channels remain exponential. 
As well, in some cases exponential lower bounds can be derived given certain mathematical conjectures \cite{junge2021geometry, moreno2026exponential}, which gives evidence that NLQC cannot be made fully polynomial.

\vspace{0.2cm}
\noindent \textbf{AI use disclosure:} The main protocol presented here giving the polynomial communication and randomness upper bound was generated by an AI system.
Henry Yuen wrote the prompt and then sent the output to the author. 
A somewhat modified variant of that AI output then was submitted to Hexagon \cite{hexagon:2612.00223v1}.
This paper should be understood as a pedagogical presentation or digestion of that AI output, rather than as original research, which we view as largely done by the AI system.
The presentation of the protocol, the improved error scaling when using shared entanglement rather than randomness, and the relationship to constructions of secret sharing schemes were understood by the author and via human-AI interaction. 
This manuscript was human-written and AI-checked.
The author takes responsibility for the correctness of the results.

\subsection{Overview of the protocol}

The protocol is easiest to understand as a quantum CDS protocol hiding a single classical bit. 
Established results (reviewed below) then allow this to be transformed into a quantum CDS protocol hiding larger number of bits, or a quantum CDS protocol hiding qubits, or an $f$-routing protocol, all with small overhead, although the transformation to $f$-routing replaces the shared randomness used in the quantum CDS with shared entanglement.  
We call the protocol described here the \emph{signed-cycle CDS protocol}. 

The signed-cycle CDS protocol relies on a carefully constructed set of states, which we call edge states, along with an extension of $f(x,y)$ to a multilinear function over $\mathbb{F}_L^n$, where $L/2-1 \leq n\leq L-2$. 
The edge states also live in an $L$ dimensional Hilbert space.
Below, we outline these two ingredients and how they come together to give an efficient protocol. 

\begin{figure}
\centering
\begin{tikzpicture}[scale=1.6,rotate=45]
  \foreach \i in {0,...,3}
    \coordinate (D\i) at ({-90*\i}:1);

  \foreach \i in {0,...,3} {
    \pgfmathtruncatemacro{\j}{mod(\i+1,4)}
    \draw[thick] (D\i) -- (D\j)
      node[midway, auto] {$\ket{e_{\i}(s_{\i})}$};
  }

  \foreach \i/\pos in {0/above right, 1/below right, 2/below left, 3/above left} {
    \fill (D\i) circle (0.05cm);
    \node[\pos] at (D\i) {$\ket{\i}$};
  }
\end{tikzpicture}
\caption{Illustration of the edge states, for the case where $L=4$. An edge state $\ket{e_i(s)}$ lives in $\text{span}(\ket{i}, \ket{i+1})$, with indices taken mod $L$, so that $\ket{e_3(s)}$ joins $\ket{3}$ and $\ket{0}$. Acting with a phase operation, say $D=\text{diag}(t_0,t_1,t_2,t_3)$ with $t_i\in\{\pm1\}$, introduces the phase $t_i$ on basis state $\ket{i}$. Up to an overall sign, an edge state $\ket{e_i(s)}$ becomes $\ket{e_i(s\, t_it_{i+1})}$ after this operation. Graphically, we can think of the phases $t_i$ as appearing at the vertices $\ket{i}$, with each edge state gaining the phases at the two vertices it is attached to.}
\label{fig:edgestatesintro}
\end{figure}
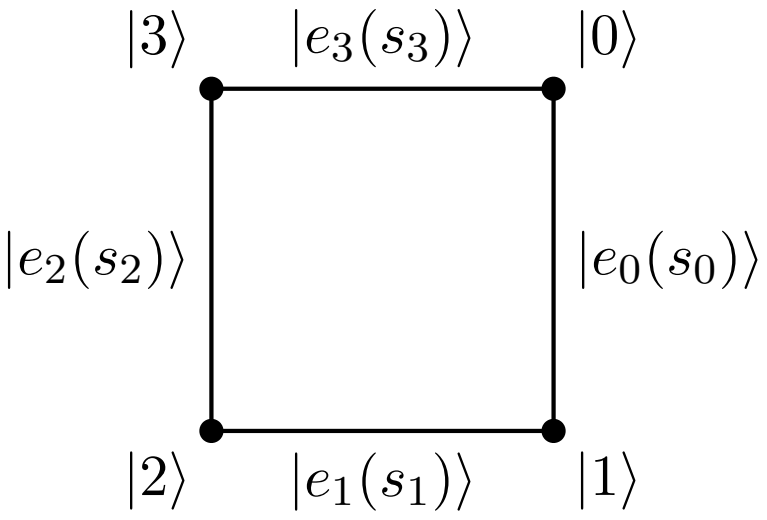

Let's first describe the edge states. 
These states live in an $L$ dimensional space with basis vectors $\{\ket{0}, \ket{1}, ..., \ket{L-1}\}$; each of them has support on just two basis states however. 
In particular, each edge state $\ket{e_i(s)}$ takes the form
\begin{align}
    \ket{e_i(s)} = \frac{1}{\sqrt{w_i+w_{i+1}}}\left( \sqrt{w_{i+1}}\ket{i}-s\sqrt{w_{i}}\ket{i+1}\right)
\end{align}
so that it is supported in $\text{span}\{\ket{i}, \ket{i+1}\}$. 
It will be helpful to picture these states as the edges in the graph shown in figure \ref{fig:edgestatesintro}, where the vertices are labelled by the basis states $\ket{i}$. 
We will use the shorthand $e_i(s)=\ketbra{e_i(s)}{e_i(s)}$. 

Next, we describe the needed multilinear extension of the function $f(x,y)$. 
The function $f(x,y)$ maps $\mathbb{F}_2^n\times \mathbb{F}_2^n\rightarrow \mathbb{F}_2$. 
We define a function $G_x(z):\mathbb{F}_L^n\rightarrow \mathbb{F}_L$, which is multilinear in $z$ (linear in each $z_i$, the coordinates of $z$), and returns $1-f(x,z)$ when we input $z$ with $z_i\in\{0,1\}$. 
We make use of polynomial interpolation of this multilinear function, from which we obtain that
\begin{align}\label{eq:interpolationintro}
    G_x(z)=\sum_{\lambda\in \mathbb{F}_L\setminus \{0\}} G_x(z-\lambda a).
\end{align}
This identity expresses the extension of $G_x$ in terms of sums over $L-1$ points on a line through $z$ running in direction $a$.
While the above is an identity over $\mathbb{F}_L$, we will need a similar statement over $\mathbb{F}_2$. 
To do this, we define an $\mathbb{F}_2$-linear function $\ell:\mathbb{F}_L\rightarrow \mathbb{F}_2$, which we choose to have $\ell(1)=1$. 
We then define the function
\begin{align}
    h_x(\lambda,z):=\begin{cases}
        \ell(G_x(\lambda^{-1}z)) \,\,\,\text{if}\,\,\, \lambda\neq 0\\
        0\qquad\qquad \,\,\,\,\,\,\,\, \text{if} \,\,\lambda = 0
    \end{cases}
\end{align}
Applying $\ell$ to both sides of equation \ref{eq:interpolationintro}, we find that $h_x$ has the following important property. 
\begin{itemize}
    \item For all $a\in \mathbb{F}_L^n$, and any bijection $i\rightarrow \lambda_i$ from $\mathbb{Z}_L\rightarrow \mathbb{F}_L$, we have $\sum_i h_x(\lambda_i,a+\lambda_i y)=1-f(x,y)$. 
\end{itemize}
We prove this in the main text (section \ref{sec:multilinearextension}). 

We can now describe the quantum CDS protocol. 
Alice, who knows the secret, will send $m$ registers $F_1,...,F_m$, each $L$ dimensional, which we call \emph{flag} registers. 
Alice and Bob share, for each $r\in[m]$, a randomly chosen pair $(i,z)$, with $i\in \mathbb{Z}_L$ and $z\in \mathbb{F}_L^n$.
Each flag register contains either a \emph{background} state, which will be $e_i(s_i)$ with $s_i=(-1)^{h_x(\lambda_i,z)}$ with $i,z$ drawn according to the shared randomness, or a \emph{pulse} state, which is just $\ket{0}$. 
The appearance of a pulse indicates that the secret is $1$; Alice will send one pulse, inserted randomly in one of the $m$ registers $\{F_r\}$, only if $b=1$. 
Otherwise, all of the flag registers are in background states. 
To learn the secret, the referee measures each register in the hopes of detecting a pulse.

As we will see, the background states are chosen in such a way that they conceal the pulse, placed randomly among them, if $f(x,y)=0$, and allow it to be detected if $f(x,y)=1$. 
More concretely, we will construct the background states so that (up to a unitary the referee can apply using Bob's message, which won't affect the argument) they take one of two forms depending on the value of $f$, which we call $\sigma_-$ (occurring for $f=0$) and $\sigma_+$ (occurring for $f=1$). 
Along with the random replacement of one of the factors when $b=1$, this leads to four possible states, 
\begin{align}
    \rho_{b=0, f=0} &= \sigma_-^{\otimes m}, \nonumber \\
    \rho_{b=1, f=0} &= \frac{1}{m}\sum_{r=1}^m \sigma_-^{\otimes m-r}\otimes \ketbra{0}{0}\otimes \sigma_-^{\otimes(r-1)}, \nonumber \\
    \rho_{b=0, f=1} &= \sigma_+^{\otimes m}, \nonumber \\
    \rho_{b=1, f=1} &= \frac{1}{m}\sum_{r=1}^m \sigma_+^{\otimes m-r}\otimes \ketbra{0}{0}\otimes \sigma_+^{\otimes(r-1)}.
\end{align}
These states have just the needed property to achieve security and correctness: 
When $f=1$, the $b=0$ and $b=1$ states are far apart, allowing the referee to learn the secret. 
When $f=0$, the $b=0$ and $b=1$ states are close, concealing the secret. 
To see correctness, we construct an explicit measurement which distinguishes $\rho_{b=0,f=1}$ and $\rho_{b=1,f=1}$. 
To see the privacy property, we show that $\ketbra{0}{0}\leq L^3 \sigma_-$, which means that $\sigma_-= p \ketbra{0}{0}+(1-p)\tau$, for $\tau$ a density matrix, with $p\geq 1/L^3$. 
This is saying that every background state is $\ket{0}$ with some reasonable probability, so that if a measurement detects a pulse, it is not clear if it came from an actual pulse sent by Alice, or from one of the $m$ states which probabilistically contain the pulse. 
For large enough $m$, these situations become indistinguishable (see lemma \ref{lemma:averagedstatecloseness}).

It remains to explain how the background states are chosen, and see that they produce suitable states $\sigma_-$ and $\sigma_+$. 
In particular, it is surprising that the referee's information they receive from Alice and Bob amounts only to these two possibilities, and not the full $(x,y)$ dependence. 
To have this occur, the background states are constructed as follows. 
Recall that to send a background state, Alice looks at her shared randomness $(i,z)$ and sends the edge state $e_i(s_i)$, with $s_i=(-1)^{h_x(\lambda_i,z)}$. 
Meanwhile, Bob sends the value $a=z-\lambda_i y\in \mathbb{F}_L^n$.
From the referee's perspective, this produces the density matrix
\begin{align}
    \sigma(x,y) = \frac{1}{L^{n+1}}\sum_{i,z} \ketbra{z-\lambda_i y}{z-\lambda_i y}\otimes e_i((-1)^{h_x(\lambda_i,z)}).
\end{align}
Now re-index this sum in terms of $a$, using $z=a+\lambda_i y$, giving
\begin{align}\label{eq:referee-sigma}
    \sigma(x,y) &= \frac{1}{L^{n+1}}\sum_{i,a} \ketbra{a}{a}\otimes e_i((-1)^{h_x(\lambda_i,a+\lambda_i y)}).
\end{align}
We claim that there is a unitary the referee can apply which brings this state to one of the two fixed states $\sigma_+$ or $\sigma_-$, with the sign depending on $f(x,y)$. 

To understand this, define a general background state $\sigma_s = \frac{1}{L}\sum_{i=0}^{L-1} e_i(s_i)$, where $s=\{s_0,...,s_{L-1}\}$.
A relative phase $s_i$ appearing in $\ket{e_i(s_i)}\propto \sqrt{w_{i+1}}\ket{i} - s_i\sqrt{w_{i}}\ket{i+1}$ is associated with an edge. 
If we apply a diagonal unitary $\text{diag}(t_0, t_1,...,t_{L-1})$ to $\sigma_s$, the phase $t_j$ acts on vertex $j$, and each edge state touching that vertex picks up the relative phase $t_j$, that is
\begin{align}
    \text{diag}(t_0, t_1,...,t_{L-1})e_i(s_i)\text{diag}(t_0, t_1,...,t_{L-1})=e_i(s_it_it_{i+1}). 
\end{align}
One thing we can do with this is to move relative phases around the cycle of edge states: we can choose the phase acting on vertex $i=0$ to be $+1$, and then choose the phase at $i=1$ to be $s_0$, which will set the phase in $e_0$ to be $+1$. 
Continuing, we define a unitary $D_s=\text{diag}(\gamma_0, \gamma_1,...,\gamma_{L-1})$ with $\gamma_0=1$, and for $j>0$, $\gamma_j:=s_0...s_{j-1}$.\footnote{Note that $D_s$ does \emph{not} have the sign string $s$ on its diagonal, but instead the string $\gamma_i$.} 
Then we obtain, for $i<L-1$, 
\begin{align}
    D_s e_i(s_i) D_s = e_i(+1)
\end{align}
and for $i=L-1$,
\begin{align}
    D_s e_{L-1}(s_{L-1}) D_s = e_{L-1}(p)
\end{align}
where $p=s_0...s_{L-1}$ is the parity of $s$. 

Returning to the referee's state in equation \ref{eq:referee-sigma}, we can have the referee apply $D_{s^a}$, with $s_{i}^a=(-1)^{h_x(\lambda_i,a+\lambda_i y)}$, controlled off the value of $a$.
That is, they apply $W=\sum_a \ketbra{a}{a}\otimes D_{s^a}$.
This produces
\begin{align}
    \sigma'(x,y)&=W\sigma(x,y)W \nonumber \\
    &=\frac{1}{L^{n+1}}\sum_a \ketbra{a}{a}\otimes \left(\left(\sum_{i\neq L-1}e_i(+1)\right) + \left(e_{L-1}((-1)^{\sum_j h_x(\lambda_j,a+\lambda_jy)}) \right)\right).
\end{align}
Moving all of the phases to one term produces the sum over $h_x$ that appears in the interpolation identity. 
Now we use the interpolation identity, so that this is
\begin{align}
    \sigma'(x,y)&=\frac{1}{L^{n+1}}\sum_a \ketbra{a}{a}\otimes \left(\left(\sum_{i\neq L-1}e_i(+1)\right) + \left(e_{L-1}((-1)^{1-f(x,y)}) \right)\right).
\end{align}
We define the states
\begin{align}
    \sigma_{+}&=\frac{1}{L}\sum_{i=0}^{L-1} e_i(+1) \nonumber \\
    \sigma_-&=\frac{1}{L}\left(\left(\sum_{i\in\{0,...,L-2\}} e_i(+1)\right)+\left( e_{L-1}(-1)\right)\right)
\end{align}
so that, with $\mu$ the maximally mixed state,
\begin{align}
    \sigma'(x,y)=\begin{cases}
        \mu\otimes \sigma_+ \,\, \text{if} \,\, f(x,y)=1, \\
        \mu\otimes \sigma_- \,\, \text{if} \,\, f(x,y)=0.
    \end{cases}
\end{align}
Because the referee can apply this unitary locally, and the state $\mu$ is fixed, the referee doesn't lose or gain any information about the secret by throwing $\mu$ away.
Thus the information received from Alice and Bob can be understood to amount to just one of the two density matrices, even though the original message before the sign-correcting unitary is applied depends on $(x,y)$ in a more complicated way. 
Thus we can consider the correctness and security of the protocol while focusing just on the state $\sigma_+$ or $\sigma_-$, which allows correctness and security to be reduced to simple properties of these two states, as outlined above. 
The states $\sigma_+, \sigma_-$ can then be checked explicitly to have the needed properties for correctness and security (see section \ref{sec:edgestates}).

\section{Definitions and background} 

\subsection{Mathematical background}

We use $\mathbb{Z}_L$ to denote the ring of integers $\{0,1,...,L-1\}$. 

We use $\mathbb{F}_L$, $L=2^q$, to denote a field consisting of vectors over $\mathbb{F}_2$ of length $q$. 
Recall that in $\mathbb{F}_{2^q}$ addition and multiplication are defined by viewing the elements of the field as polynomials over $\mathbb{F}_2$. 
More explicitly, we associate the vector $\vec{c}=(c_{q-1}, c_{q-2},...,c_0)$ with the polynomial $p_{\vec{c}}(t)=c_{q-1}t^{q-1}+...+c_1t+c_0$. 
Adding elements $\vec{c}, \vec{c}'$ is done by adding the polynomials, which just reduces to the usual vector addition (with elements added mod 2). 
Multiplying elements is done by multiplying the corresponding polynomials, i.e. $\vec{c}\cdot \vec{c}'$ is defined such that $p_{\vec{c}\cdot \vec{c}'}(t)=p_{\vec{c}}(t)\cdot p_{\vec{c}'}(t)$.
When doing so, the right hand side should be computed mod a fixed choice of irreducible degree $q$ polynomial (a polynomial that doesn't factor). 

Given any finite field $\mathbb{F}_k$, $k$ a prime power, we also define the group $\mathbb{F}^\times_k$, which consists of the elements of $\mathbb{F}_k$ with $0$ removed, and only uses the multiplication operation.
The group $\mathbb{F}^\times_k$ is always cyclic. 

We make use of the following simple fact about polynomials over finite fields.
\begin{lemma}\label{lemma:polynomialsums}
If $L$ is a power of $2$, and $p\in \mathbb{F}_L[u]$ is a polynomial of degree at most $L-2$, then $\sum_{u\in \mathbb{F}_L} p(u)=0$. 
\end{lemma}
\begin{proof}\,
By linearity it suffices to prove the claim for the polynomial $u^d$, for $0\leq d\leq L-2$.
If $d=0$, the sum is $\sum_{u\in \mathbb{F}_L}u^0=\sum_{u\in \mathbb{F}_L}1=L\equiv 0$, as claimed.
If $d\neq 0$, use that $\mathbb{F}_L^\times$ is a cyclic group, so that there exists an element $\gamma\in \mathbb{F}_L^\times$ such that $\gamma^r$ varies over every (non-zero) element of $\mathbb{F}_L$ when varying the integer $r$.
Note that for $0< d< L-1$, $\gamma^d\neq 1$.
Then,
\begin{align}
    \sum_{u\in \mathbb{F}_L} u^d=\sum_{u\in \mathbb{F}_L, u\neq 0} u^d=\sum_{r=0}^{L-2} \gamma^{rd} = \frac{\gamma^{d(L-1)}-1}{\gamma^d-1}=0
\end{align}
where the first equality uses that $0^d=0$ and the last equality follows because $\mathbb{F}_L^\times$ is a cyclic group of order $L-1$.
\end{proof}

Another useful fact about finite fields is the following. 

\begin{lemma}\label{lemma:Wilsons}\textbf{(Wilson's theorem)}
    For any finite field $\mathbb{F}_q$, we have that
    \begin{align}
        \prod_{v\in \mathbb{F}^\times_q} v= -1
    \end{align}
\end{lemma}
This is a variant of Wilson's theorem, usually stated for fields $\mathbb{Z}_p$ with $p$ prime, which says that $(p-1)!=-1 \mod p$. 

\subsection{Quantum information tools}

We label the dimension of a Hilbert space $\mathcal{H}_A$ by $d_A$, and the (base 2) log dimension by $n_A=\log d_A$.

We quantify the distance between quantum states with the one-norm distance, 
\begin{align}
    \Vert\rho-\sigma\Vert_1 = \tr|\rho-\sigma| \: .
\end{align}
The trace distance is defined as $\frac{1}{2}\Vert \rho-\sigma\Vert_1$.
We define the fidelity of quantum states by
\begin{align}
    F(\rho,\sigma)=\Vert \sqrt{\rho}\sqrt{\sigma}\Vert^2_1 \: .
\end{align}
This is related to the trace distance by the Fuchs--Van de Graaf inequalities, 
\begin{align}\label{eq:FVdG}
    1-\sqrt{F(\rho,\sigma)}\leq \frac{1}{2}\Vert \rho-\sigma \Vert_1 \leq \sqrt{1-F(\rho,\sigma)} \: .
\end{align}

We will make use of the following lemma, proven in \cite{anshu2017quantum}. 
\begin{lemma}\label{lemma:averagedstatecloseness}\textbf{(Convex split lemma)}
    Let $\rho, \sigma$ be density matrices and $c$ a constant, with $\rho\leq c \,\sigma$. 
    For $m\geq 1$, let 
    \begin{align}
        \Omega= \frac{1}{m} \sum_{r=1}^m \sigma^{\otimes (r-1)}\otimes \rho \otimes \sigma^{\otimes m-r}.
    \end{align}
    Then, 
    \begin{align}
        F(\Omega, \sigma^{\otimes m}) \geq \frac{1}{1+c/m}.
    \end{align}
\end{lemma}

\subsection{Definitions and properties of quantum CDS}

In this section we review the definitions of quantum CDS and $f$-routing, and recall some of their basic properties. 

\begin{definition}\label{def:CDQS}
    A \textbf{quantum conditional disclosure of secrets} task is defined by a choice of function $f:\{0,1\}^{2n}\rightarrow \{0,1\}$, and a $d_Q$ dimensional Hilbert space $\mathcal{H}_Q$ which holds the secret.
    Alice and Bob share a resource system $\Psi_{AB}$, with $A$ held by Alice and $B$ held by Bob. 
    The task involves inputs $x\in \{0,1\}^{n}$ and system $Q$ given to Alice, and input $y\in \{0,1\}^{n}$ given to Bob.
    Alice sends message system $M_0$ to the referee, and Bob sends message system $M_1$. 
    Label the combined message systems as $M=M_0M_1$.
    Label the quantum channel defined by Alice and Bob's combined actions $\mathcal{N}_{Q\rightarrow M}^{x,y}$. 
    We put the following two conditions on a CDQS protocol. 
    \begin{itemize}
        \item $\epsilon$\textbf{-correct:} On 1-inputs, there exists a channel $\mathcal{D}^{x,y}_{M\rightarrow Q}$, called the decoder, such that the decoder approximately inverts the combined actions of Alice and Bob. That is 
        \begin{align}
            \forall (x,y)\in \{0,1\}^{2n} \,\,\, s.t. \,\, f(x,y)=1,\,\,\, \frac{1}{2}\Vert\mathcal{D}^{x,y}_{M\rightarrow Q}\circ \mathcal{N}^{x,y}_{Q\rightarrow M} - \mathcal{I}_{Q\rightarrow Q}\Vert_\diamond \leq \epsilon\,.
        \end{align}
        \item $\delta$\textbf{-secure:} There exists a quantum channel $\mathcal{S}_{\varnothing \rightarrow M}^{x,y}$, called the simulator, which produces an output close to the one seen by the referee but which doesn't depend on the input state of $Q$. That is
        \begin{align}
            \forall (x,y)\in \{0,1\}^{2n} \,\,\, s.t. \,\, f(x,y)=0,\,\,\, \frac{1}{2}\Vert\mathcal{S}_{\varnothing \rightarrow M}^{x,y} \circ \tr_Q - \mathcal{N}_{Q\rightarrow M}^{x,y}\Vert_\diamond \leq \delta\,.
        \end{align}
    \end{itemize}
\end{definition}

In practice, we will usually take the secret $Q$ to be classical, and we label it $b\in\{0,1\}$.
In the classical secret case, the correctness condition is replaced with the requirement that the recovery operation determine the secret with probability at least $1-\epsilon$. 
A quantum CDS protocol that works for arbitrary quantum states will also work with the $Q$ system fixed to be one of the two basis states $\ket{0}, \ket{1}$.
Conversely, the quantum one-time pad can be used to hide a quantum secret using two instances of a quantum CDS protocol hiding a classical bit. 
We state this formally in the next theorem. 

\begin{theorem}\label{thm:sCDStoqCDQ}
    An $\epsilon$-correct and $\delta$-secure quantum CDS protocol hiding $2n$ bits and using $n_M$ bits or qubits of message and resource state $\Psi_{AB}$ gives a quantum CDS protocol which hides $n$ qubits, is $2\sqrt{\epsilon}$-correct and $\delta$-secure using $n_M$ classical bits or qubits of message plus $n$ additional qubits of message, and uses resource state $\Psi_{AB}$. 
\end{theorem}
We don't give the proof, but it is straightforward and essentially the same as proofs of very similar statements in \cite{allerstorfer2023relating, asadi2025conditional}. 

The following relationship between CDQS and $f$-routing was proven in \cite{allerstorfer2023relating}.
\begin{theorem}\label{thm:CDQSandfRouting}
    An $\epsilon$-correct $f$-routing protocol that routes $n$ qubits implies the existence of an $\epsilon$-correct and $\delta=2\sqrt{\epsilon}$-secure $\CDQS$ protocol that hides $n$ qubits using the same entangled resource state and the same message size. 
    An $\epsilon$-correct and $\delta$-secure $\CDQS$ protocol hiding secret $Q$ using a resource state $\Psi_{AB}$ consisting of $n_E$ qubits, and $n_M$ qubit messages implies the existence of a $\max\{\epsilon,2\sqrt{\delta} \}$-correct $f$-routing protocol that routes system $Q$ using the purification of $\Psi_{AB}$ (with either one of the parties holding the purification) and $O(n_M+n_E)$ qubits of message. 
\end{theorem}

Another result we will need, proven in \cite{asadi2025conditional}, establishes an amplification theorem for quantum CDS: If a quantum CDS protocol is sufficiently correct and private, then there is a transformation which increases the resource cost by a factor of $k$, while reducing the error and privacy leakage parameters by factors of $2^{-\Omega(k)}$. 
We give the theorem here. 
\begin{theorem}\label{thm:amplification}
    There exist parameters $\epsilon_0, \delta_0$ such that the following holds. 
    Let F be a $\CDS$ protocol for a function $f$ that supports one bit secrets with correctness error $\epsilon\leq \epsilon_0$ and privacy error $\delta\leq \delta_0$, and uses $n_M$ qubits of message and $n_E$ qubits of shared resource state. 
    Then for every integer $k$ there exists a $\CDS$ G for $f$ with $k$-bit secrets and privacy and correctness errors of $2^{-\Omega(k)}$. 
    Protocol $G$ uses at most $O(kn_E)$ qubits of shared entangled state, and at most $O(k(n_M+n_E))$ qubits of communication. 
\end{theorem}
Concretely, we can choose $\epsilon_0=\delta_0=10^{-7}$. 
Note that the specific numerical values for the thresholds $\epsilon_0, \delta_0$ given above differ from those in \cite{asadi2025conditional}, which contains an error when it numerically evaluates these constants. 
Additionally, we are beginning with a protocol that hides a single classical bit of secret, while \cite{asadi2025conditional} considers quantum secrets. 
Formally then we need to apply theorem \ref{thm:sCDStoqCDQ} to get a quantum secret protocol, then the theorem of \cite{asadi2025conditional} to amplify. 
These steps result thresholds consistent with the $10^{-7}$ value given. 

A comment regarding the amplification theorem is that the theorem guarantees the amplified protocol will use a resource state which is not too much larger than the original protocol, but does not make a promise about the form of that state. 
In particular, if we begin with a CDS protocol that has shared randomness only, after amplification it may use shared entanglement. 
Indeed, the transformation used in \cite{asadi2025conditional} to prove the theorem involves purifying the resource state. 

\subsection{Polynomial interpolation and private information retrieval}\label{sec:interpolationandPIR}

While not strictly needed to understand our proof, it is clarifying to view the technique described here in the context of private information retrieval \cite{chor1998private}. 
While there are several flavours of private information retrieval, it will be helpful to consider the following simple setting. 
Suppose we have a function $f:\{0,1\}^n\times \{0,1\}^n\rightarrow \{0,1\}$. 
There are $L-1$ servers $S_1,...,S_{L-1}$, who all hold $x\in \{0,1\}^n$. 
A player would like to compute $f(x,y)$, without revealing $y$ to any of the servers. 
We assume the servers are not collaborating; i.e. each server only sees the data sent to it by the player. 

To obtain $f(x,y)$, the player considers a multilinear extension of $g_x(y)=f(x,y)$ over the field $\mathbb{F}_L$. 
We will need $L\geq n+2$, and for $L$ to be a prime power. 
Because it is the choice that we need for our CDS protocol, and because it simplifies some statements, we take $L=2^k$ for this discussion as well. 
Concretely, we can use the following extension of $f(x,y)$, 
\begin{align}
    G_x(z)=\sum_{b\in\{0,1\}^n} f(x,b)\prod_{j=1}^n (b_jz_j+(1-b_j)(1-z_j)).
\end{align}
The argument $z$ here lives in $\mathbb{F}_L^n$, and this is clearly linear in each component $z_i$ of $z$. 
Notice that if $z\in\{0,1\}^n$, then the product is 1 iff $z=b$. 
Thus on Boolean inputs we get $G_x(z)=f(x,z)$.

To query $f(x,y)$, the player draws a random value $a\in \mathbb{F}_L^n$ and chooses any bijection $i\rightarrow u_i$, where $i\in\{1,...,L-1\}$ and $u_i\in \mathbb{F}_L\setminus 0$.
The player then sends $y+u_ia$ to server $i$, who sends back $G_x(y+u_i a)$. 
From these $L-1$ values of $G_x$, we claim the player can reconstruct $f(x,y)$.
Meanwhile, each server only sees one value $y+u_ia$ with $a$ uniformly random, $u_i$ non-zero, so does not learn anything about $y$. 
Note that the communication cost of this scheme involves $n\log L=O(n\log n)$ bits sent to each server, and $\log L$ bits sent back from each server to the player. 
Since there are $L-1$ servers, the total communication cost is $O(n^2\log n)$. 

The reason why the player can reconstruct the value $f(x,y)$ is polynomial interpolation. 
To see this, we define
\begin{align}
    g(u)=G_x(y+u a).
\end{align}
This is a polynomial of degree at most $n\leq L-2$.
We can express $g(0)=f(x,y)$ in terms of the values of $g(u)$ at any $n+1$ other points in $\mathbb{F}_L$. 
The usual statement of polynomial interpolation is that we can express the value of a degree $n$ polynomial at one point, say $u=u_0$, as a linear combination of its values at $n+1$ other points.
We will specifically consider using all $L-1\geq n+1$ other points in $\mathbb{F}_L$, so we have the general form
\begin{align}
    g(u_0)=\sum_{u\neq u_0} c_u g(u). 
\end{align}
Here $u\in \mathbb{F}_L$. 
The coefficients $c_u$ are determined by Lagrange's polynomial interpolation formula, 
\begin{align}
    c_u = \prod_{v\neq u,u_0} \frac{u_0-v}{u-v}. 
\end{align}

Let's now apply this interpolation procedure to $g(0)$ specifically.
From our discussion of interpolation above, this is
\begin{align}
    g(0) = \sum_{u\neq 0} c_u g(u)
\end{align}
with
\begin{align}
    c_u &= \prod_{v\neq 0,u} \frac{v}{u-v} = \frac{u^{-1}\prod_{v\neq 0} v}{\prod_{v\neq u,0}(u-v)} =\frac{u^{-1}\cdot (-1)}{\prod_{v\neq u,0}(u-v)}.
\end{align}
In the numerator we invoked lemma \ref{lemma:Wilsons} (Wilson's theorem). 
For the denominator, use $\prod_{v\neq 0,u}(u-v)=\prod_{v'\in \mathbb{F}_L^\times\setminus \{u\}}v'=u^{-1}\prod_{v'\in \mathbb{F}_L^\times}v'=u^{-1}(-1)$, where the last equality follows from lemma \ref{lemma:Wilsons}. 
This gives $c_u=1$ for every $u$, and so
\begin{align}
    g(0) = \sum_{u\neq 0} g(u). 
\end{align}
Recall that $g(0)=G_x(y)=f(x,y)$, and that, for $u\neq 0$, $g(u)=G_x(y+ua)$, so this is
\begin{align}\label{eq:Gandf}
    f(x,y)=\sum_{u\neq 0}G_x(y+ua).
\end{align}
In the PIR scheme, this identity allows the player to learn $f(x,y)$: they just take the sum of each response from the $L-1$ servers. 
We will make use of a nearly identical interpolation identity in the context of CDS.

\section{Polynomial upper bound on quantum CDS} 

In this section we go through the construction of the signed-cycle CDS protocol, and give a proof of its correctness and security. 
As outlined in the introduction, the first ingredient we need in the construction is a multilinear extension of the function $1-f(x,y)$, and a suitable interpolation identity for that extension. 

\subsection{Extension to a multilinear polynomial}\label{sec:multilinearextension}

Let $L=2^k$ be the smallest power of 2 which is at least $n+2$. 
We consider the field $\mathbb{F}_L$. 
Considering the function $g_x(y)=1-f(x,y)$, we will make this a multi-linear function over $\mathbb{F}_L^n$.
To do this, define
\begin{align}
    G_x(z)=\sum_{b\in\{0,1\}^n} (1-f(x,b))\prod_{j=1}^n (b_jz_j+(1-b_j)(1-z_j)).
\end{align}
Notice that if $z\in\{0,1\}^n$, then the product is 1 iff $z=b$. 
Thus on Boolean inputs, we get $G_x(z)=1-f(x,z)$. 
Using the polynomial interpolation identity of equation \ref{eq:Gandf}, we have that, for all $a\in \mathbb{F}_L^n$,
\begin{align}\label{eq:1minusfandG}
    1-f(x,y)=\sum_{u\neq 0}G_x(y+ua).
\end{align}
In the CDS protocol, we will want to make use of this interpolation identity, but we will need to bring this identity down to live over $\mathbb{F}_2$. 
To map to $\mathbb{F}_2$ without breaking the identity, we use a map $\ell:\mathbb{F}_L\rightarrow \mathbb{F}_2$ which is 1) $\mathbb{F}_2$-linear and 2) has $\ell(1)=1$. 
Linearity ensures $\ell$ distributes over the sum, and $\ell(1)=1$ ensures that $\ell$ acts trivially on $1-f(x,y)\in\{0,1\}$.
Applying $\ell(\cdot)$ to both sides of equation \ref{eq:1minusfandG} we obtain 
\begin{align}\label{eq:ellGidentity}
    1-f(x,y)&=\sum_{u\neq 0}\ell(G_x(y+ua)).
\end{align}
To construct $\ell$ explicitly, we can view elements of $\mathbb{F}_L \cong \mathbb{F}^k_2$ as column vectors of length $k$ with entries in $\mathbb{F}_2$. 
Then $\ell$ can be any map represented as multiplication with a row vector $(a_k, ..., a_2,1)$.

To package identity \ref{eq:ellGidentity} above in a way that will be convenient later, we define the function
\begin{align}
    h_x(\lambda,z):=\begin{cases}
        \ell(G_x(\lambda^{-1}z)) \,\,\,\text{if}\,\,\, \lambda\neq 0,\\
        0\qquad\qquad \,\,\,\,\,\,\,\,\, \text{if} \,\,\lambda = 0.
    \end{cases}
\end{align}
Then we can observe that
\begin{align}
    1-f(x,y)&=\sum_{u\neq 0}\ell(G_x(y+ua)) \nonumber \\
    &=\sum_{\lambda \neq 0}\ell(G_x(y+\lambda^{-1}a)) \nonumber \\
    &=\sum_{\lambda \neq 0}\ell(G_x(\lambda^{-1}(\lambda y+a))) \nonumber \\
    &= \sum_{\lambda}h_x(\lambda, a+\lambda y)
\end{align}
where we substituted $u=\lambda^{-1}$ in the second line, and used that $h_x(0, \cdot)=0$ in the last line. 

We restate this result as the next lemma. 
Additionally, we give a self contained proof of the lemma that uses the power sums lemma (lemma \ref{lemma:polynomialsums}) rather than polynomial interpolation, though the polynomial interpolation route is also a formal proof.\footnote{The proof from the power sums lemma is succinct but somewhat mysterious, so we include both perspectives here.}

\begin{lemma}\label{lemma:hsum}
    For all $x,y\in\{0,1\}^n$ and all $a\in \mathbb{F}^n_L$, 
    \begin{align}
        \sum_{\lambda\in \mathbb{F}_L}h_x(\lambda,a+\lambda y)=1-f(x,y)
    \end{align}
\end{lemma}
\begin{proof}\,
Let's first rewrite the sum using its definition and some algebra, 
\begin{align}
    \sum_{\lambda\in \mathbb{F}_L}h_x(\lambda,a+\lambda y) &= \sum_{\lambda\neq 0} \ell(G_x(\lambda^{-1}(a+\lambda y))) \nonumber \\
    &=\sum_{\lambda\neq 0} \ell(G_x(\lambda^{-1}a+ y))
\end{align}
Next, we use linearity of $\ell(\cdot)$ to pull the sum inside $\ell$, 
\begin{align}
    \sum_{\lambda\in \mathbb{F}_L}h_x(\lambda,a+\lambda y)&= \ell\left(\sum_{\lambda\neq 0}G_x(\lambda^{-1}a+ y)\right) \nonumber \\
    &= \ell\left(\sum_{u\neq 0} G_x(ua+ y) \right) \nonumber \\
    &=\ell\left(\sum_{u\neq 0} p(u)\right)
\end{align}
The last line defines the polynomial $p(u)=G_x(ua+y)$. 
Recall that $G_x$ has degree at most $n$, and $n\leq L-2$ by our choice of $L$, so then $p(u)$ is a polynomial with degree at most $L-2$ and we can apply lemma \ref{lemma:polynomialsums}, 
\begin{align}
    \sum_{\lambda\in \mathbb{F}_L}h_x(\lambda,a+\lambda y)&= \ell\left(-p(0)\right) \nonumber \\
    &= \ell\left(p(0)\right) \nonumber \\
    &= \ell\left(G_x(y)\right) \nonumber \\
    &=1-f(x,y)
\end{align}
as needed. 
\end{proof}

The use of polynomial interpolation in CDS is in some sense surprising: While in PIR the scheme is used to hide the input $y$ from the servers, in CDS there is no privacy requirement on the input $y$.
The signed-cycle CDS scheme uses polynomial interpolation in a different way: Alice's quantum message depends on $G_x(\lambda^{-1}_iz)$, for randomly chosen $z$ and $i$. 
Bob sends the referee the value $a=z-\lambda_i y$, so that from the referee's perspective Alice's quantum message depends on $G_x(\lambda_i^{-1}(a+\lambda_i y))$. 
The quantum state hiding the secret when $f(x,y)=0$ relies on the referee's view involving averaging over the index $i$. 
Thus the referee must not be able to learn $i$, or (equivalently) $\lambda_i$. 
Because $z$ is random, the referee indeed doesn't learn $\lambda_i y$ from $a=z-\lambda_i y$, preserving security.
But, the quantum state (averaged over $i$) sent by Alice should depend on $f(x,y)$, so that it can reveal the secret when $f(x,y)=1$.
The averaging over $i$ then produces sums of the $G_x(\lambda_i^{-1} (a+\lambda_i y))$ values, so that by an interpolation identity the quantum state ends up depending on $f(x,y)$ as needed.

We describe the construction of the needed quantum states next. 

\subsection{Edge states and cycles}\label{sec:edgestates}

Consider a Hilbert space $\mathcal{H}_C$ with basis $\{\ket{0}, ..., \ket{L-1}\}$. 
We are interested in the states
\begin{align}
    \ket{e_i(s_i)} = \frac{\sqrt{w_{i+1}}\ket{i}-s_i\sqrt{w_i}\ket{i+1}}{\sqrt{w_i+w_{i+1}}}
\end{align}
which we call \emph{edge states}, where we define the weights
\begin{align}\label{eq:weights}
    w_0=\frac{1}{2}, \,\,\,\, \text{for} \,\, i>0,\,\,\,\,\,w_i=\frac{1}{2(L-1)}. 
\end{align}
We will use the notation
\begin{align}
    e_i(s_i)=\ketbra{e_i(s_i)}{e_i(s_i)}.
\end{align}
Define the \emph{background state} for a sign pattern $s\in \{\pm 1\}^{L}$, 
\begin{align}
    \sigma_s=\frac{1}{L}\sum_{i\in \mathbb{Z}_L} \ketbra{e_i(s_i)}{e_i(s_i)}.
\end{align}
We will call $p=s_0...s_{L-1}$ the parity of the background state. 
The CDS protocol will involve Alice sending an edge state $e_i$ with a random choice of $i$.
The referee's description of Alice's message then involves the background state. 

The background states have a somewhat strange property, which we call their \emph{topological property}, that we will make use of. 
To appreciate this, return to the viewpoint on edge states we gave as figure \ref{fig:edgestatesintro}. 
The edge states are associated to edges in a cycle graph, where the vertices are labelled by basis states and the edges correspond to states which have those states in their superposition. 
Applying a unitary $D=\text{diag}(t_0, ..., t_{L-1})$, $t_i\in\{+1,-1\}$, an edge state satisfies
\begin{align}
    D\ket{e_i(s)}&=t_i\ket{e_i(t_it_{i+1}s)}
\end{align}
as can be checked. 
The overall phase won't matter. 
We can think of the phases $t_i$ as appearing at the vertices of the graph, and each edge state touching that vertex gaining that relative phase.

Let's suppose that one party holds the background state $\sigma_s$. 
Further, they know the string $s$. 
Then, while acting with just a diagonal unitary with $\pm 1$ on the diagonal, they can never change the parity of the string $s$. 
To see this, define the diagonal unitary $D_j=I-2\ketbra{j}{j}$ which has $+1$ everywhere except a $-1$ on the $j$th entry.
This will change the signs in $\ket{e_{j-1}(s_{j-1})}$ and $\ket{e_{j}(s_{j})}$ and no other edge states, so $D_j \sigma_sD_j=\sigma_{s'}$ where $s'$ has the same parity as $s$. 
Thus these diagonal unitaries cannot change the parity of the background states set of signs. 
But all other diagonal unitaries are just products of the $D_j$, so no sign diagonal unitary can change the parity of a background state. 

We can however otherwise control the set of signs $s$ appearing in $\sigma_s$. 
In particular sign diagonal unitaries can be used to force the background state to become one of two fixed states, 
\begin{align}
    \sigma_+&:=\sigma_{\{+,...,+,+\}},\nonumber \\
    \sigma_-&:=\sigma_{\{+,...,+,-\}}.
\end{align}
To implement this we use the following unitaries.  
\begin{definition}\label{def:signfixing}\textbf{(Sign-fixing unitaries)}
We define the unitary $D_s=\text{diag}(\gamma_0, \gamma_1, ..., \gamma_{L-1})$, where we define $\gamma_0=1$, and for $i>0$ we define $\gamma_i=s_0...s_{i-1}$.
\end{definition}
The next lemma expresses that the sign-fixing unitaries can be used to take background states $\sigma_s$ to one of $\sigma_+$ or $\sigma_-$. 
\begin{lemma}\label{lemma:Daction}
We have $D_s\ket{0}=\ket{0}$, and
\begin{align}
    D_s\sigma_s D_s=\sigma_p
\end{align}
where $p=\prod_{i=0}^{L-1} s_i$. 
\end{lemma}
\begin{proof}\,
First, suppose that $i\neq L-1$, then
\begin{align}
    D_s e_i(s_i) D_s = e_i(s_i\gamma_i\gamma_{i+1})  = e_i(+)
\end{align}
where the last line uses the definition of $\gamma_i$, $\gamma_i=s_0...s_{i-1}$. 
Now take the $i=L-1$ case. 
\begin{align}
    D_s e_{L-1}(s_{L-1}) D_s &= e_{L-1}(s_{L-1}\gamma_{L-1}\gamma_0) = e_{L-1}(s_0....s_{L-1}) = e_{L-1}(p).
\end{align}
Now consider the action of $D_s$ on the averaged state $\sigma_s$,
\begin{align}
    D_s\sigma_s D_s &= \frac{1}{L}\sum_i D_s e_i(s_i) D_s \nonumber \\
    &=\frac{1}{L}\left(\left(\sum_{i\neq L-1} e_i(+) \right)+ e_{L-1}(p)\right) \nonumber \\
    &= \sigma_{p}
\end{align}
as claimed. 
\end{proof}

We can now explain what is meany by the topological property of the background states. 
Under the action of the sign diagonal unitaries the parity of a background state is left invariant. 
In the CDS protocol, the signs are chosen according to $s_{i,z}=(-1)^{h_x(\lambda_i, z)}$. 
Bob sends $a=z-\lambda_i y$, so from the referee's view this phase is effectively $s_{i}^a=(-1)^{h_x(\lambda_i, a+\lambda_i y)}$. 
The parity of these phases then records the sum $\sum_i h_x(\lambda_i, a+\lambda_i y)=1-f(x,y)$, so that the function value is controlling the parity and hence whether the referee sees $\sigma_+$ or $\sigma_-$.
As we see in the next section, the parity also controls how easily a pulse mixed in with the message systems is distinguished from a background state. 
This then ensures that when $f(x,y)=0$, the pulse is hidden, while if $f(x,y)=1$ the pulse can be detected with large probability. 

\subsection{Background states vs. pulses}

In the signed-cycle CDS protocol, when Alice sends a (randomized choice of) edge state the referee sees the background state $\sigma_{s}$, with the values in the string $s$ related to evaluations of $h_x$, and the parity related to $f(x,y)$. 
As described in the protocol overview, if the secret $b$ is $1$, Alice will sometimes replace her edge state with the pulse $\ket{0}$. 
The referee, when $f(x,y)=1$, tries to distinguish the pulse from the background to learn the secret. 
Recall also that when $f(x,y)=1$, the background state is $\sigma_+$, or at least is related to $\sigma_+$ by a sign-fixing unitary. 
We need then that when $f(x,y)=1$ there is a measurement that distinguishes $\ketbra{0}{0}$ from $\sigma_+$.  

Define the state
\begin{align}
    \ket{v_*}=\sum_i \sqrt{w_i} \ket{i}
\end{align}
and the projector $\Pi_*=\ketbra{v_*}{v_*}$. 
The projective measurement $\{\Pi_*, I-\Pi_*\}$ is a good measurement for distinguishing $\sigma_+$ from $\ketbra{0}{0}$, as expressed in the next lemma.  

\begin{lemma}\label{lemma:Pistarandsigmaplus}
The projector $\Pi_*$ satisfies
\begin{enumerate}
    \item $\tr(\Pi_*\sigma_+) = 0$,
    \item $\tr(\Pi_* \ketbra{0}{0}) =\frac{1}{2}$.
\end{enumerate}
\end{lemma}

\begin{proof}\,
1) First, we write out the trace in terms of the definitions of $\Pi_*$ and $\sigma_+$: $\tr(\Pi_*\sigma_+)=\frac{1}{L}\sum_{i} |\braket{v_*}{e_i(+)}|^2$. 
Then notice that, using the definition of the edge state $\ket{e_i(+)}$, 
\begin{align}
    \braket{v_*}{e_i(+)} \propto \sqrt{w_i}\sqrt{w_{i+1}}-\sqrt{w_{i+1}}\sqrt{w_{i}}=0
\end{align}
so that $\tr(\Pi_*\sigma_+)=0$, as needed. 

2) Again using the definition of $\ket{v_*}$, 
\begin{align}
    \braket{v_*}{0} = \sqrt{w_0} = \frac{1}{\sqrt{2}}
\end{align}
so then $\tr(\Pi_* \ketbra{0}{0})=\frac{1}{2}$.
\end{proof}

We now have a way of distinguishing pulses and backgrounds when $f(x,y)=1$. 
Next, we will need to see that when $f(x,y)=0$, so that a background is related by a sign fixing unitary to $\sigma_-$, any pulse will be hidden by the background. 
The next lemma gives the needed property. 
Note that we do not obtain that the background and pulse states are close; instead, we show just that the background $\sigma_-$ contains a significant amount of $\ketbra{0}{0}$ in its ensemble decomposition. 
Then, if we send several background states and randomly replace one of them with a pulse, the all-background state and 1-pulse states become close. 
This is a consequence of lemma \ref{lemma:averagedstatecloseness}, the convex split lemma.
We give the needed property of the background state to apply the convex split lemma next. 

\begin{lemma}\label{lemma:sigmaminus}
$\sigma_- \geq \frac{1}{L^3} \mathbb{I}$ and so also $\ketbra{0}{0}\leq L^3 \sigma_-$.
\end{lemma}

\begin{proof}\,
Consider any vector $\ket{v}\in \mathbb{C}^L$. 
Our goal is to lower bound $\bra{v}\sigma_-\ket{v}$ in terms of $\Vert v\Vert$, since if $\bra{v}\sigma_-\ket{v}\geq \alpha \Vert v\Vert^2$ for every $\ket{v}$ then $\sigma_-\geq \alpha \mathbb{I}$.

Define another vector $\ket{u}$ by $u_j=v_j/\sqrt{w_j}$. 
Then, 
\begin{align}
    \braket{e_i(s)}{v}= \sqrt{\frac{w_iw_{i+1}}{w_i+w_{i+1}}}(u_i-su_{i+1}) = \sqrt{c_i}(u_i-su_{i+1}). 
\end{align}
The last equality defines $c_i$. 
We can compute from the above the value of $\bra{v}\sigma_-\ket{v}$, 
\begin{align}
    \bra{v}\sigma_-\ket{v} &= \frac{1}{L}\sum_i |\braket{e_i(s_i)}{v}|^2 \nonumber \\
    &=\frac{1}{L}\sum_ic_i|(u_i-s_iu_{i+1})|^2.
\end{align}
Recall that the sign pattern for $\sigma_-$ is $(+,+,...,+,-)$, so if we define
\begin{align}
    d_i&=(u_i-u_{i+1}) \,\,\, \text{for} \,\, 0\leq i\leq L-2 \nonumber \\
    d_{L-1}&=(u_{L-1}+u_{0})
\end{align}
then we have that
\begin{align}
    \bra{v}\sigma_-\ket{v} &= \frac{1}{L}\sum_i c_i |d_i|^2.
\end{align}
The $c_i$ can be computed explicitly for any $i$, using equation \ref{eq:weights}. 
We find that $c_i\geq \frac{1}{4(L-1)}$, so 
\begin{align}\label{eq:vsigmav}
    \bra{v}\sigma_-\ket{v} &\geq \frac{1}{4L(L-1)}\sum_i |d_i|^2.
\end{align}
It remains to bound the sum over the $d_i$. 

To do this, we invert the relation between the $d_i$ and $u_i$. 
Assuming $0\leq i<L$, using $d_i=u_i-u_{i+1}$, 
\begin{align}
    u_i = d_i + u_{i+1} = d_i + d_{i+1} + u_{i+2} =...
\end{align}
We can continue in this way, until we hit $u_{L-1}$, at which point we get a $-u_0$ in the sum because $d_{L-1}=u_{L-1}+u_0$, 
\begin{align}
    u_i = d_i + ...+ d_{L-1} - u_0
\end{align}
Then we continue substituting in for $u_0$ using $u_i = d_i + u_{i+1}$, until we reach $u_i$ again, 
\begin{align}
    u_i = (d_i + ...+ d_{L-1}) - (d_0+...+d_{i-1}) - u_i
\end{align}
so then
\begin{align}
    2u_i=\sum_{j=i}^{L-1}d_j - \sum_{j=0}^{i-1}d_{j}.
\end{align}
This also means, for an appropriate vector of signs $\vec{\epsilon}$, that $2u_i = \langle \vec{\epsilon}, \vec{d}\rangle$, and so by Cauchy-Schwarz, 
\begin{align}
    |2u_i|^2 = |\langle \vec{\epsilon}, \vec{d}\rangle|^2 \leq \left(\sum_{k=0}^{L-1} |\epsilon_k|^2\right) \cdot \left(\sum_{j=0}^{L-1} |d_j|^2 \right) = L\left(\sum_{j=0}^{L-1} |d_j|^2 \right).
\end{align}
Thus we have
\begin{align}
    |u_i|^2 \leq \frac{L}{4}\left(\sum_{j=0}^{L-1} |d_j|^2 \right)
\end{align}
Now consider $\Vert v\Vert^2$, 
\begin{align}
    \Vert v\Vert^2 &= \sum_{i} w_i |u_i|^2 \nonumber \\
    &\leq \frac{L}{4}\left(\sum_{i=0}^{L-1}w_i \right)\left(\sum_{j=0}^{L-1} |d_{j}|^2 \right) \nonumber \\
    &=\frac{L}{4}\left(\sum_{j=0}^{L-1} |d_{j}|^2 \right)
\end{align}
Rearranging this, 
\begin{align}
    \sum_{j=0}^{L-1} |d_{j}|^2 \geq \frac{4}{L}\Vert v\Vert^2.
\end{align}
This gives the needed lower bound on $\sum_{j=0}^{L-1} |d_{j}|^2$. 

Now we can return to equation \ref{eq:vsigmav} and make use of the last line, 
\begin{align}
    \bra{v}\sigma_-\ket{v} &\geq \frac{1}{L^3} \Vert v \Vert^2
\end{align}
which gives that $\sigma_- \geq \frac{1}{L^3}\mathbb{I}$, as needed.
\end{proof}

We now have the needed ingredients to begin constructing the signed-cycle CDS protocol. 

\subsection{Flag gadget}

The signed-cycle CDS protocol will consist of repeated use of a simpler subroutine, which we call the \emph{flag gadget}. 
Choose any assignment $\nu:\mathbb{Z}_L\rightarrow \mathbb{F}_L$, which we take to be one-to-one. 
We write $\nu(i)=\lambda_i\in \mathbb{F}_L$.

\begin{subroutine}
Let Alice and Bob share a uniformly random pair $(i,z)\in \mathbb{Z}_L\times \mathbb{F}_L^n$.
Then,
\begin{itemize*}
    \item Bob sends $a_{i,z}=z-\lambda_i y\in \mathbb{F}_L^n$ to the referee.
    \item Alice sends a register labelled $F$, which is
    \begin{itemize*}
        \item $\ket{0}$ when she is sending a \textbf{pulse}.
        \item $\ket{e_i(s_{i,z})}$, with $s_{i,z}=(-1)^{h_x(\lambda_i,z)}$ when she is sending a \textbf{background}. 
    \end{itemize*}
\end{itemize*}
\end{subroutine}
When considering the referee's viewpoint, we need to average over the value of $(i,z)$.
When sending a pulse the state sent by Alice and Bob is, as seen by the referee,
\begin{align}
    \tau^{\text{pulse}} &=\frac{1}{L^{n+1}}\sum_{i,z} \ketbra{a_{i,z}}{a_{i,z}}\otimes \ketbra{0}{0} \nonumber \\
    &=\frac{1}{L^n}\sum_{a} \ketbra{a}{a}\otimes \ketbra{0}{0}.
\end{align}
In the second line, we use that the sum over $(i,z)$ varies over all $a$, with each $a$ coming from $L$ different instances of $(i,z)$. 
When sending a background, the state is
\begin{align}
    \tau^{\text{bkd}} &= \frac{1}{L^{n+1}}\sum_{i,z}\ketbra{a_{i,z}}{a_{i,z}} \otimes \ketbra{e_i(s_{i,z})}{e_i(s_{i,z})} \nonumber \\
    &= \frac{1}{L^{n}}\sum_{a}\ketbra{a}{a} \otimes \frac{1}{L}\sum_{i}\ketbra{e_i(s_{i}^{a})}{e_i(s_{i}^a)} \nonumber \\
    &= \frac{1}{L^{n}}\sum_{a}\ketbra{a}{a} \otimes \sigma_{s^{a}}
\end{align}
In the second equality, we reindex the sum as over $a,i$ rather than $z,i$, which we can do because $a=z-\lambda_i y$ gives a bijection between $z$ and $a$ at fixed $i$, and define $s^a$ to be the sign pattern with entries $s_i^a=(-1)^{h_x(\lambda_i, a+\lambda_i y)}$.
Define the unitary:
\begin{align}
    W=\sum_{a\in \mathbb{F}_L^n} \ketbra{a}{a} \otimes D_{s^a}
\end{align}
where $D_{s^a}$ is the sign-fixing unitary of definition \ref{def:signfixing}. 
Note that $W$ depends on $x,y,a$, which the referee knows. 
Then we will prove the following.

\begin{lemma}\label{lemma:Waction}
The unitary $W$ acts on the background and pulse states according to
\begin{align}
    W\tau^{\text{pulse}}W^\dagger &= \mu\otimes \ketbra{0}{0} \nonumber \\
    W \tau^{\text{bkd}}W^\dagger &= \mu\otimes \sigma_{p}
\end{align}
where $p=+$ if $f(x,y)=1$, and $p=-$ if $f(x,y)=0$. 
\end{lemma}
\begin{proof}\,
Let's first of all look at the case of a pulse, which is simple. 
Then since $D_{s^a}\ket{0}=\ket{0}$, $W\tau^{\text{pulse}}W^\dagger =\tau^{\text{pulse}}=\mu\otimes \ketbra{0}{0}$, as needed.  

Now consider the background state. 
Using the definition of $W$, form of the background state, and lemma \ref{lemma:Daction} to understand the action of $D_s$, we get
\begin{align}
    W\tau^{\text{bkd}}W^\dagger &= \frac{1}{L^{n}}\sum_{a}\ketbra{a}{a} \otimes D_{s^{a}}\sigma_{s^{a}}D_{s^{a}} \nonumber \\
    &= \frac{1}{L^{n}}\sum_{a}\ketbra{a}{a} \otimes \sigma_{p} \nonumber \\
    &= \mu\otimes \sigma_p
\end{align}
where $\mu$ is the maximally mixed state and
\begin{align}
    p=\prod_{i=0}^{L-1} s^a_i=\prod_{i=0}^{L-1} (-1)^{h_x(\lambda_i,a+\lambda_i y)} = (-1)^{\sum_{i=0}^{L-1} h_x(\lambda_i,a+\lambda_i y)} = (-1)^{1-f(x,y)}.
\end{align}
In the above expression, the last line comes from lemma \ref{lemma:hsum}. 
This gives $p=+1$ when $f(x,y)=1$, and $p=-1$ when $f(x,y)=0$, as needed. 
\end{proof}

\subsection{The basic protocol}

\begin{protocol}\label{protocol:simpleinstance} \textbf{(Signed-cycle CDS protocol)}
The protocol uses the following randomness:
    \begin{itemize*}
        \item \textbf{Shared randomness:} For each $r\in [m]$, independent uniform pairs $(i_r,z_r)\in \mathbb{Z}_L\times \mathbb{F}_L^n$. 
        \item \textbf{Alice's private randomness:} A value $j\in[m]$. 
    \end{itemize*}
Alice and Bob's actions are as follows:
\begin{itemize*}
    \item \textbf{Alice:} Sends the flag registers $F_1,...,F_m$. For all $F_r$, $r\neq j$, she sends the background. For $F_j$, she sends the pulse if $b=1$, and the background if $b=0$. 
    \item \textbf{Bob:} For each $r\in[m]$, sends the address values $a_r=z_r-\lambda_{i_r}y$. 
\end{itemize*}
Then, if the referee sees that $f(x,y)=1$, they attempt to recover the secret as follows. 
First, the referee applies $D_{s^{a_r}}$ to $F_r$.
They measure $\{\Pi_*, \mathbb{I}-\Pi_*\}$ for each $F_r$. 
If \emph{any} of these measurements return $\Pi_*$, output 1. Otherwise, output 0. 
\end{protocol}

\begin{theorem}
    Protocol \ref{protocol:simpleinstance} is a quantum CDS protocol with correctness $\epsilon=1/2$, and privacy $\delta=\sqrt{\frac{L^3}{m}}$, using $O(m \log n)$ qubits of quantum communication, $O(m n \log n)$ classical bits of communication, and $O(m n \log n)$ bits of shared randomness.
\end{theorem}
\begin{proof}\,
First of all consider the case where $f(x,y)=1$, in which case the referee should be able to recover the secret.

Further, take $b=0$. 
The referee does $W$ to each $F_r$, so each $F_r$ ends up in the state
\begin{align}
    \mu \otimes \sigma_+
\end{align}
by lemma \ref{lemma:Waction}.
And overall we obtain
\begin{align}
    \mu^{\otimes m}\otimes (\sigma_+)^{\otimes m}.
\end{align}
The first part isn't used further in recovering, so we can throw it away. 
Now using lemma \ref{lemma:Pistarandsigmaplus}, we know that $\tr(\Pi_* \sigma_+)=0$, so that none of the measurements will return $\Pi_*$, and the referee will always output $0$, which is (perfectly) correct. 

Now suppose $b=1$. 
Then, for exactly one of the $F_r$ (chosen randomly according to the value $j$) the flag register is placed in the $\ket{0}$ state.
On this register, lemma \ref{lemma:Pistarandsigmaplus} tells us we obtain outcome $\Pi_*$ with probability $1/2$, in which case the referee correctly outputs $b=1$. 
Thus this protocol has overall correctness $1/2$ (we take the worst-case over values of the secret).  

Now suppose that $f=0$, so that the referee should not be able to see the secret. 
Then we want to see that the $b=0$ and $b=1$ states produced by the players are close in trace distance. 
When $b=0$, no pulses are sent, so the state is (after the referee's application of the $D_{s^a}$ operations)
\begin{align}
    \rho_0=\sigma_{-}^{\otimes m}
\end{align}
where the minus sign appears because of lemma \ref{lemma:Waction}. 
When $b=1$, one pulse is sent, randomly on the $j$th flag register. 
Thus rather than $(\sigma_-)^{\otimes m}$, the referee obtains the convex split state
\begin{align}
    \rho_1=\frac{1}{m}\sum_{r=1}^m \sigma_- \otimes ...\otimes \ketbra{0}{0}\otimes ...\otimes \sigma_-
\end{align}
where the $r$th factor is replaced with $\ketbra{0}{0}$, and all others are $\sigma_-$.
Next, use that from the convex split lemma (lemma \ref{lemma:sigmaminus}), we have that 
\begin{align}
    \ketbra{0}{0} \leq L^3 \sigma_-.
\end{align}
This allows us to use lemma \ref{lemma:averagedstatecloseness} with $c=L^3$, to bound the fidelity between $\rho_0$ and $\rho_1$, finding
\begin{align}
    F(\rho_0,\rho_1) \geq \frac{1}{1+L^3/m}.
\end{align}
Translated to the trace distance, this is
\begin{align}
    \frac{1}{2}\Vert \rho_0-\rho_1 \Vert_1 \leq \sqrt{\frac{L^3}{m}}
\end{align}
so that this protocol is $\delta=\sqrt{\frac{L^3}{m}}$ secure.

The resource accounting can be checked directly by inspection of protocol \ref{protocol:simpleinstance}:
The dominant contribution to the randomness comes from the shared random variable $z\in \mathbb{F}_L^n$, one for each $r\in[m]$, so that the cost is $mn \log L=O(mn\log n)$. 
Alice is the only player to use quantum communication, consisting of the $m$ registers $F_1...F_m$, each $L$ dimensional, so this is $m \log L=O(m\log n)$ qubits of communication. 
Meanwhile, Bob sends the $m$ variables $a_r$, each in $\mathbb{F}_L^n$, so this is $m n \log L=O(mn\log n)$ bits.  
\end{proof}

Notice that this protocol is only $\epsilon=1/2$ correct, and $\delta=\sqrt{\frac{L^3}{m}}$ secure. 
Thus by increasing $m$, we can make it arbitrarily secure but have no control over the correctness. 
In the next section we discuss amplification methods, which will allow us to achieve arbitrary correctness and security. 
Note also that the $\epsilon=1/2$ correctness here descends from the choice of weights $w_i$, where we choose a heavy weight for the $\ket{0}$ state, $w_0=1/2$. 
By adjusting the choice of the weights $w_i$ it is possible to increase correctness of this protocol, but at the cost of decreasing privacy. 

\subsection{Amplification to small error and leakage}

The basic protocol we described above can be made arbitrarily private by increasing $m$, but the correctness is fixed at $\epsilon=1/2$. 
To improve correctness, we can repeat the protocol in parallel a number $t$ times, then have the referee take the secret to be $1$ if he sees a pulse in any of the $t$ instances of the protocol. 
This improves correctness, while degrading privacy (if we keep $m$ fixed). 
This is the content of the next theorem. 

\begin{theorem}\label{thm:basicrepetition}
    For every function $f:\{0,1\}^n\times \{0,1\}^n\rightarrow \{0,1\}$, there is a CDS protocol which:
    \begin{itemize*}
        \item Uses a quantum message from Alice consisting of $O(tm\log n)$ qubits.
        \item A classical message from Bob of size $O(tmn\log n)$.
        \item Shared randomness of size $O(tmn\log n)$. 
        \item Has correctness $\epsilon=(1/2)^t$ and privacy $\delta=\sqrt{\frac{tL^3}{m}}$.
    \end{itemize*} 
\end{theorem}
\begin{proof}\,
This follows immediately by repeating the basic signed-cycle CDS protocol $t$ times in parallel.
When $f(x,y)=1$, the referee outputs $b=1$ as the secret if they see a pulse in any of the $t$ instances of the signed-cycle.

The $t$-fold repetition increases the costs of the protocol by a factor of $t$, leading to the stated quantum communication, classical communication, and randomness costs. 
In the basic protocol, there was a probability of $1/2$ that $b=1$ but the pulse is not detected. 
With $t$ repetitions, we would need that all $t$ instances fail, leading to an error probability of $(1/2)^t$, as claimed. 

For privacy, recall that when $f(x,y)=0$ the referee's $b=0$ and $b=1$ states were found to satisfy $F(\rho_{b=0,f=0}, \rho_{b=1,f=0})\geq \frac{1}{1+L^3/m}$. 
In the case of the $t$-fold parallel repetition of the protocol, we label the referee's possible states by $\rho'_{b=0,f=0}, \rho'_{b=1,f=0}$, and we have
\begin{align}
    F(\rho_{b=0,f=0}', \rho_{b=1,f=0}') = F(\rho^{\otimes t}_{b=0,f=0},\rho^{\otimes t}_{b=1,f=0}) \geq \left(\frac{1}{1+L^3/m} \right)^{t}
\end{align}
Converting this to the trace distance via Fuchs--van de Graaf, we have
\begin{align}
    \frac{1}{2}\Vert\rho_{b=0,f=0}'- \rho_{b=1,f=0}'\Vert_1 \leq \sqrt{\frac{tL^3}{m}}
\end{align}
\end{proof}

\begin{corollary}
    At correctness $\epsilon$ and privacy $\delta$, every function $f:\{0,1\}^n\times \{0,1\}^n\rightarrow \{0,1\}$ can be implemented in the CDS model using:
    \begin{itemize*}
        \item A quantum message from Alice consisting of $O(n^3\log n\frac{(\log(1/\epsilon))^2}{\delta^2})$ qubits.
        \item A classical message from Bob of size $O(n^4\log n\frac{(\log(1/\epsilon))^2}{\delta^2})$.
        \item Shared randomness of size $O(n^4\log n\frac{(\log 1/\epsilon)^2}{\delta^2})$.
    \end{itemize*} 
\end{corollary}
\begin{proof}\,
Follows immediately from the last theorem by solving $\epsilon=(1/2)^t$ and $\delta = \sqrt{\frac{tL^3}{m}}$ for $m$, $t$ and inserting into the resource costs given. 
\end{proof}

This corollary gives a polynomial scaling for quantum message CDS for every function, using only shared randomness. 
If we are willing to upgrade to shared entanglement, we can achieve somewhat better parameters, in particular improving the scaling with the privacy error. 

\begin{corollary}
    There exists a quantum CDS protocol achieving correctness $\epsilon$ and privacy $\delta$ for every function $f:\{0,1\}^n\times \{0,1\}^n\rightarrow \{0,1\}$ using:
    \begin{itemize*}
        \item Messages from Alice and Bob consisting of $O(n^4(\log n)(\log(1/\nu)))$ qubits.
        \item Entanglement consisting of a $O(n^4(\log n)(\log(1/\nu)))$ qubit shared state.
    \end{itemize*}
    where $\nu=\min\{\epsilon,\delta\}$. 
\end{corollary}

\begin{proof}\,
    Using theorem \ref{thm:basicrepetition}, we choose $t$ a large enough constant that $\epsilon'=(1/2)^t\leq \epsilon_0$, the threshold value appearing in the amplification theorem \ref{thm:amplification}.
    Then, we choose $m$ large enough so that $\delta' = \sqrt{\frac{tL^3}{m}}\leq \delta_0$, with $\delta_0$ the privacy threshold in theorem \ref{thm:amplification}, which makes $m=O(n^3)$.  
    This gives us a CDS protocol with privacy and correctness below threshold, using $O(n^4\log n)$ bits of communication from Bob, $O(n^3\log n)$ qubits of communication from Alice, and shared randomness $O(n^4\log (n))$.

    Now, let $\nu=\min\{\epsilon, \delta\}$, and apply the amplification theorem with $k=\log(1/\nu)$. 
    Then, we obtain a quantum CDS protocol achieving error $\epsilon \leq \nu$, privacy $\delta \leq \nu$, and using the claimed resources. 
\end{proof}

\section{Forbidden-graph secret sharing with polynomial size shares}\label{sec:secretsharing}

A secret sharing scheme takes a secret, which we take to be classical, and distributes it among $N$ parties in such a way that only certain subsets of parties, deemed authorized, can reconstruct the secret. 
The remaining parties should not learn anything about the secret.
In the approximate case, authorized subsets should recover the secret with probability $1-\epsilon$ and the density matrices of unauthorized subsets should be $\delta$ close in trace distance to a density matrix which is independent of the secret. 

Label the parties involved in the scheme by $P_1,...,P_N$. 
The set of authorized subsets is denoted $\mathcal{A}$, and the set of unauthorized subsets is denoted $\mathcal{U}$.
We typically take $\mathcal{U}=\mathcal{A}^c$, so that every subset is unauthorized unless explicitly deemed authorized. 
In this case, the set of subsets $\mathcal{A}$ defines the \emph{access structure} of the scheme. 
A general access structure can be described by a monotone function $a:\{0,1\}^N\rightarrow \{0,1\}$.
To do this, we describe the subsets of $N$ parties using strings of length $N$, where string $x$ corresponds to the subset $A_x=\{P_i:x_i=1\}$. 
Then, the function $a(x)$ is 1 when $A_x$ is authorized, and 0 otherwise. 
To define a valid access structure, the function $a(x)$ should be monotone: this expresses that if a set $A'$ contains an authorized set $A$, then $A'$ must also be authorized. 
Other than this monotonicity constraint, the access structure corresponding to every monotone Boolean function can be realized \cite{ito1989secret,karchmer1993span, smith2000quantum, gottesman2000theory}.

An important question concerns the efficiency of secret sharing schemes, as measured by the total size of their shares. 
For arbitrary monotone functions, the most efficient schemes use shares of total size $O((3/2)^{N+o(N)})=O(2^{0.585N+o(N)})$ \cite{applebaum2021upslices}.
The best lower bounds on the total share size meanwhile are only ${\Omega}(N^2/\log N)$ \cite{csirmaz1997size}\footnote{In the quantum case less is known about lower bounds, but see \cite{sarvepalli2011bounds}.}, leaving a large gap.
To make progress, some simpler classes of functions have been studied and given interesting upper bounds. 
For functions computed by polynomial-sized monotone span programs, it is known that they have secret sharing constructions with polynomial-sized shares \cite{karchmer1993span}. 
Another interesting class of access structures are defined by graphs \cite{sun1997secret}, which we define next. 

\begin{definition}
A forbidden graph access structure is defined by a graph $G=(V,E)$, where each vertex $v_i\in V$ in the graph labels a party and each edge $(v_i,v_j)\in E$ labels a pair of parties that is unauthorized.\footnote{Note that in some references the edges label the authorized sets.} 
Further, we take each singleton subset to be unauthorized. 
We take every other non-empty subset to be authorized.
\end{definition}

In \cite{beimel2014cryptographic}, it is shown how to construct forbidden graph secret sharing schemes from private simultaneous message (PSM) protocols. 
In fact, as has been noted since then \cite{beimel2021linear, liu2017conditional}, it suffices to use a CDS scheme.
Using their construction a CDS scheme for arbitrary functions with message size $F(\log N)$ leads to forbidden graph secret sharing schemes with share size $O(F(\log N)\log N)+O((\log N)^2)$. 
The best previous constructions were based on classical CDS protocols with message size $2^{O(\sqrt{(\log N)(\log\log N)})}$ \cite{liu2017conditional}.
Here, we point out that using the signed-cycle CDS scheme, we achieve arbitrary forbidden graph secret sharing schemes with only $\text{poly}(\log N)$ sized shares, so total share size of $N\cdot \text{poly} (\log N)$.

Heuristically, the construction works by covering the given graph by a log number of bipartite graphs, and then using a CDS scheme to construct a secret sharing scheme corresponding to each bipartite graph. 
These secret sharing schemes can then be combined to construct a scheme for the full graph.
Note that we are only reviewing the construction of \cite{beimel2014cryptographic} here, which is likely unfamiliar to a quantum information reader, and along the way pointing out that the construction continues to work when the CDS scheme uses quantum messages and is approximately correct and approximately private. 

Let's first recall a graph theoretic result which states that an arbitrary graph $G$ on $N$ vertices can be written as the union of a log number of bipartite graphs. 
Throughout this section, we take $N=2^n$ so that $N$ is a power of $2$. 
\begin{lemma}\label{lemma:graphcovering}
    Given any graph $G=(V,E)$ on $N$ vertices, there exists a set of subgraphs $G_1, ...., G_m$, with $m\leq \log N$ such that
    \begin{itemize*}
        \item Each $G_i$ is bipartite. 
        \item For each edge $(u,v)$ in $G$, there exists an $i$ such that $(u,v)\in G_i$.
    \end{itemize*}
\end{lemma}
\begin{proof}\,
Label the $N$ vertices of $G$ with strings $x$ of length $n=\log N$.
Let $G_i$ be defined as follows. 
Define $L_i$ to be all those vertices in $V$ labelled by strings $x$ with $x_i=0$, and $R_i$ to be all those vertices in $V$ labelled by strings $x$ with $x_i=1$. 
Then $L_i\cup R_i=V$. 
Then include in $G_i$ all those edges in $E$ which span $L_i$ and $R_i$, but no further edges. 
This makes $G_i$ a bipartite graph with respect to the division of its vertices into the subsets $L_i$ and $R_i$. 

It remains to see that every edge in $G$ is in at least one of the $G_i$. 
To see why, consider any edge $(u,v)\in E$. Since $u\neq v$, the labels of $u,v$ must differ in at least one index, so there exists an $i$ such that $x[u]_i\neq x[v]_i$. 
But then one of $u,v$ will be in $L_i$, and the other in $R_i$, so $(u,v)$ is in the edge set of $G_i$, as needed. 
\end{proof}

Next, we consider sharing a classical secret to a forbidden graph access structure, in the special case where the graph is bipartite. 

\begin{lemma}\label{lemma:bipartitegraphfromCDS}
    Suppose that for every function $f$ there is a CDS scheme, using no entanglement, on $2n$ bit inputs using quantum messages consisting of $O(F(n))$ qubits. 
    Then, every forbidden graph secret sharing scheme hiding $O(1)$ size secrets and based on a bipartite graph with $N=2^n$ vertices can be constructed with share size $O(F(n))+O(n)$. If the CDS scheme is $\epsilon$-correct and $\delta$-private, then the resulting secret sharing scheme is as well. 
\end{lemma}

\begin{proof}\,
    Let $G$ be the forbidden access structure graph, and $L, R$ a bipartition of its vertices. 
    These each consist of at most $N=2^n$ vertices, so can be labelled with strings of length $n$, which we call $x$ and $y$. 
    Let the maps from strings to vertices be labelled $u$ and $v$, so that $u[x]$ is a vertex in $L$, and $v[y]$ is a vertex in $R$. 
    Then we define the function $f(x,y)$ which is 0 if $(u[x],v[y] )$ is an edge in $G$, and 1 otherwise. 

    To construct the scheme, we first of all encode the secret into a $(3,N)$ threshold scheme, and distribute this to the players. 
    This ensures all subsets of size 3 or larger are authorized. 
    Next, share the secret in a $(2,|L|)$ scheme and distribute the shares to the parties in $L$, and in a $(2,|R|)$ scheme to the parties in $R$. 
    This authorizes all subsets of size 2 which are fully in either $L$ or $R$. 
    These threshold schemes could be constructed using for instance Shamir's scheme, which has share size $O(n)$.

    The remaining step is to share the secret to those pairs $(u,v)$ with $u\in L$, $v\in R$, $(u,v)\notin E$, but no further pairs, and to no singleton sets. 
    To avoid the singleton sets, take the secret $s$ and encode it as $s_1\oplus s_2$ for random $s_2\in\{0,1\}$.
    Then, give $s_2$ to every party in $R$, but no party in $L$. 
    This ensures no singleton is authorized. 
    Next, distribute $s_1$ as follows.
    We consider a CDS protocol for the function $f(x,y)$. Let $M_a(x,s_1,r)$ be the quantum register holding Alice's message, computed from input $x$, secret $s_1$, and randomness $r$. Similarly, let $M_b(y,r)$ be Bob's message. 
    Then draw a single instance of the randomness $r$ and give each vertex $u[x]$ message $M_a(x,s_1,r)$, and each vertex $v[y]$ message $M_b(y,r)$.\footnote{Note that this step would not be possible if the CDS scheme used shared entanglement.} 
    This ensures each pair $(u,v)\not\in E$ is authorized, by the correctness property of the CDS scheme, while the remaining pairs $(u,v)\in E$ remain unauthorized, using the privacy property of the CDS scheme. 
    This contributes size $F(n)+1$ to the share size. 
\end{proof}

Next, we can combine these ingredients to give the CDS based protocol for constructing efficient secret sharing schemes for all forbidden graph access structures. 

\begin{theorem}\label{thm:CDStoSS}
Suppose that for every function $f$ there is a CDS scheme, using no entanglement, on $2n$ bit inputs using quantum messages consisting of $O(F(n))$ qubits.
Then, every secret sharing scheme with a forbidden graph access structure can be realized with shares of size $O(nF(n)+n^2)$. 
If the CDS scheme is $\epsilon$-correct and $\delta$-private, then the resulting secret sharing scheme is $n\epsilon$-correct and $\delta$-private.
\end{theorem}
\begin{proof}\,
Consider any forbidden graph access structure, defined by a graph $G$, on $N$ vertices.
First, we invoke lemma \ref{lemma:graphcovering} to obtain a log sized list of bipartite graphs $\{G_1, ..., G_{n}\}$ such that each edge in $G$ is in at least one of the $G_i$. 
Let $\mathcal{A}_H$ be the list of authorized sets associated to a graph $H$. 

We claim that $\mathcal{A}_G=\cap_{i} \mathcal{A}_{G_i}$. 
To see this, first note that all triples and larger subsets are in $\mathcal{A}_G$, and also in every $G_i$, so these sets are correctly in both sides of the equality above. 
It remains to consider subsets of size 2. 
First suppose that $(u,v)\not\in G$, so that this is an authorized pair in $\mathcal{A}_G$. 
Then we claim that $(u,v)$ is authorized in every $\mathcal{A}_{G_i}$. 
If $G_i$ has $u,v$ on one side of the bipartition, then $(u,v)$ is authorized in $G_i$ by construction. 
If $G_i$ has $u,v$ on opposite sides of the bipartition, then since $(u,v)$ is not in $G$, it is not in $G_i$ by construction, so is authorized. 
Now suppose that $(u,v)\in G$, so this pair is not in $\mathcal{A}_G$. 
Then we know $(u,v)$ is in at least one of the $G_i$, so is not in that $\mathcal{A}_{G_i}$, so is not in $\cap_i \mathcal{A}_{G_i}$, as needed. 

Now, given the secret $s$, choose a random set of $\{s_i\}$ such that $s=s_1\oplus...\oplus s_{n}$. 
Then distribute each $s_i$ as the secret in a secret sharing scheme to the access structure $\mathcal{A}_{G_i}$, using independent randomness for each scheme. 
Then since every $s_i$ needs to be known to determine $s$, $s$ will be hidden in the access structure $\cap_i \mathcal{A}_{G_i}$, so by the last paragraph will be distributed to $\mathcal{A}_G$. 

The total cost here comes from $n$ instances of forbidden bipartite graph secret sharing schemes, so has share size at most $O(nF(n)+n^2)$. 

The correctness $n\epsilon$ comes from the $n$ uses of the CDS scheme, and the fact that the final secret $s$ is recorded as $s=s_1\oplus...\oplus s_n$. 
If the scheme storing $s_i$ is $\epsilon$-correct so that it recovers the secret with probability $1-\epsilon$, by a union bound $s$ is recovered with probability at least $1-\epsilon n$. 

For privacy, note that in the final secret sharing scheme the accessible share $S=S_1...S_n$ consists of the $n$ shares $S_i$ from each of the secret sharing scheme constructed for the access structures $\mathcal{A}_{G_i}$. 
Since we are considering an unauthorized set, we know that at least one of those shares is unauthorized, say share $S_{i^*}$. 
Then by lemma \ref{lemma:bipartitegraphfromCDS}, the density matrix $\rho_{S_{i^*}}(s_{i^*})$ share will be $\delta$-close to one independent of $s_{i^*}$. 
If we replace that share in the overall state with the $s_i$ independent state, the overall density matrix $\rho_S$ becomes independent of $s$. 
Thus $\rho_S(s)$ is $\delta$-close to a density matrix which is independent of $s$. 
\end{proof}

Finally, we can invoke the signed-cycle CDS construction and its scaling to obtain efficient secret sharing schemes for forbidden graph access structures. 
Note that because the CDS scheme used is imperfect, and is invoked $n$ times, an additional overhead appears when achieving constant error in the final secret sharing scheme. 

\begin{corollary}
    Every forbidden graph secret sharing scheme on $N=2^n$ parties can be realized with shares consisting of $O\left(n^5(\log n) \frac{(\log(n/\epsilon))^2}{\delta^2}\right)$ qubits, where we require $\epsilon$-correctness and $\delta$-privacy in the secret sharing scheme. 
\end{corollary}
\begin{proof}\,
We invoke our construction of CDS with $O\left(n^4 (\log n) \frac{(\log(1/\epsilon'))^2}{\delta'^2}\right)$ size messages and apply theorem \ref{thm:CDStoSS}.
Since this theorem involves using $n$ instances of the CDS scheme, to achieve constant correctness we need to take $\epsilon'=\epsilon/n$. 
\end{proof}

\section{Role of superposition and many-server PIR in the protocol}

For worst-case functions, the signed-cycle CDS protocol gives a dramatic improvement over previous CDS protocols. 
It is interesting to try and reflect on how the techniques in this protocol compare to earlier ones, and on the role of quantum resources in this construction. 

The most efficient previous CDS protocol was found in \cite{liu2017conditional}, which achieves communication cost of $2^{O(\sqrt{n\log n})}$, and uses only classical resources. 
A very high level view of the protocol is as follows.
We consider a 2 server PIR scheme for a function $F^x(y)=f(x,y)$.
Alice, who knows the function $F^x$ but not the value $y$, plays the role of one of the PIR servers and sends the server's response to a query at some point $r$, call it $G(r)$, where $r$ is shared randomness.
Bob, who knows the value $y$ and secret $b$\footnote{Note that above we had only Alice know the secret, but by using one extra shared random bit and one extra bit of message any protocol where they both know the secret can be transformed into one where only Alice knows the secret: Alice and Bob run the both-know CDS protocol on the additional random shared bit $s$, then Alice sends $s\oplus b$ to the referee.} but not the function $F^x$, sends a point $r'=r+bu_y$ the second server should be queried at.
Here $u_y$ is a vector that depends on $y$ (in a way we don't specify here). 
The referee plays the role of the second server and computes $G(r')$.
If $b=1$, the two query points $r$ and $r'$ are distinct and the referee can compute $F^x(y)$. 
If $b=0$, the two query points are the same, the referee cannot recover $F^x(y)$, and in fact the reconstruction procedure ends up returning $0$ in this case. 
Thus the reconstruction procedure yields $b\cdot F^x(y)$. 
Note also that the referee knows $F^x(y)$, since they are given $(x,y)$. 
When $f(x,y)=1$ then, they know the reconstruction procedure is returning $b$. 
When $f(x,y)=0$, the reconstruction procedure is always returning $0$ and not revealing the secret. 

For privacy in these schemes we need that the messages $G(r), r'=r+bu_y$ do not reveal the secret. 
This isn't automatic; in fact as written the referee can use $G(r)$ to learn about $r$ and then use this to recover $b$ from Bob's message. 
However, for appropriate reconstruction procedures it is possible to further mask the messages: Alice sends $G(r)+c$ with $c$ random, and then Bob sends $\langle c, u_y\rangle$, which suffices to remove the effect of adding $c$ from the reconstruction procedure. 
We don't review these procedures in detail here, but see \cite{liu2017conditional}.

The best known 2 server PIR schemes use super-polynomial communication, leading to the super-polynomial cost of previous CDS schemes. 
If we allow for enough servers however, PIR becomes easy. 
Indeed, in section \ref{sec:interpolationandPIR} we considered $L-1\geq n+1$ servers and explicitly constructed a scheme for $n$ bit functions using $O(n^2\log n)$ communication.
This transition occurs because $f(x,y)$ can always be extended to a degree $n$ polynomial (over $\mathbb{F}^n_L$ with $L-1\geq n+1$) and once you have more servers than the degree of the polynomial, simple polynomial interpolation allows the value of the function at the point of interest to be fixed by the value of the function at many other (randomized) points. 
Thus we emphasize that while the signed-cycle CDS scheme uses PIR technology, as do the previous best protocols, the signed-cycle scheme uses PIR technology from a many-server PIR, and then leverages the simple polynomial interpolation possible there to achieve efficiency.

How do we leverage a $L-1\geq n+1$ server PIR, in a CDS protocol with only 2 players and 1 referee? 
The structure of the $L-1$ server PIR scheme lives in the $L$ dimensional Hilbert space the protocol exploits, and the choice of the edge states constructed there. 
Recall that Alice sends the edge states with the phase $s_i=(-1)^{h_x(\lambda_i, z)}$, which, because of Bob's message, is (after reindexing) the phase $s_i=(-1)^{h_x(\lambda_i, a+\lambda_i y)}$. 
The product of these phases is related to $f(x,y)$, via the interpolation identity. 
The referee, who does not know $i$, sees the chosen edge state averaged over $i$, which is what we called the background state $\sigma_s$. 
The topological structure of the background state is key to having the product of these phases control the density matrix, and hence the function value control the density matrix.
The fact that the edge states are superpositions of two basis states, and two edge states see each phase in a diagonal unitary acting on the message allows for this topological property.\footnote{We find it surprising that the background states are probabilistic sums over a large number of states, and those states are just superpositions of 2 basis states. Nonetheless this is enough `quantumness' to have this key topological property appear.} 

The remaining trick is to have the two density matrices fixed by $f(x,y)$ either conceal the secret, or reveal the secret, conditional on $f(x,y)$.
The overlap property (lemma \ref{lemma:sigmaminus}) and measurement property (lemma \ref{lemma:Pistarandsigmaplus}) ensure this. 
A key achievement of the AI-system seems to have been to find states which have the topological property described above, and hence the simple dependence on $f(x,y)$, and simultaneously have the measurement and overlap features needed to conceal or reveal the secret.

\section{Discussion}

The CDS protocol described here uses polynomial-sized quantum messages and shared classical randomness to implement any function. 
One remarkable feature of this protocol is that it is a super-polynomial improvement over all known classical protocols, even for worst-case functions. 
We are not aware of any other analogous situations in computational complexity, communication complexity, or query complexity, where instead quantum advantage requires special structure and does not appear generically.
This observation may be suggestive that a classical polynomial CDS protocol also exists, but we leave exploration of this possibility to future work.
On the other hand, in most other settings simple counting arguments indicate that both the quantum and classical worst-case behaviour is exponential, and hence forbids a worst-case speed up. 
In CDS however, there is no known counting argument that gives an exponential worst case behaviour, in either the classical or quantum settings. 
Thus the door is in principle open to a worst-case super-polynomial quantum improvement. 

The protocol here relies on surprisingly light mathematical machinery. 
For instance, the previous best classical protocols rely on the construction of large matching vector families, a sophisticated combinatorial result. 
In comparison, the signed-cycle CDS protocol uses only standard polynomial interpolation, clever choices of quantum states, and the convex split lemma.  
It would be interesting to understand where else a similar strategy can be applied, and especially to understand if the signed-cycle strategy has a classical analogue.  

We can ask about various natural improvements to the given protocol. 
Bogner \cite{bogner2026linear} achieves linear entanglement, exponential communication, and an exact implementation, whereas the protocol here has (super-linear but) polynomial entanglement, polynomial communication, and an imperfect implementation. 
Recently, \cite{hexagon:2612.00364v1} claims polynomial communication and entanglement, along with an exact protocol.

Additionally, we can ask about the computational cost of implementing quantum CDS. 
By a simple counting argument, worst-case functions require exponential computational cost, from at least one party. 
However, we can ask which functions can be implemented with fully efficient quantum (or classical) CDS protocols, wherein fully efficient means polynomial distributed resources, and polynomial computational resources.
This is especially relevant for $f$-routing, where we wish to find difficult instances, and the protocol here reveals that communication and entanglement are never larger than polynomial.\footnote{Note however that since in the $f$-routing scenario the honest player only needs $O(1)$ quantum resources, even polynomial cost for the attacker may be acceptable.} 
See \cite{asadi2025linear, may2026quantum, renard2026computational} for work in this direction.
Notice that the signed-cycle protocol shows that functions with efficiently computable multilinear extensions have computationally efficient CDS protocols.\footnote{We noted one particular multilinear extension procedure that works for every function, and involves computing $f$ on every input, but more structured functions may have simpler extensions.}

Given the quantum CDS upper bound described here, it is natural to wonder about improved upper bounds for other related settings in quantum and classical information-theoretic cryptography.
One closely related setting is secret sharing.
As we discussed in section \ref{sec:secretsharing}, CDS protocols imply the existence of subclasses of secret sharing schemes, and a standard upper bound on CDS comes from the size of a secret sharing scheme \cite{GERTNER2000592, cree2023code}.
One extension, which we believe is possible but that we have not explored, is to consider $k$-party CDS with $k>2$. 
It would be interesting to understand how the signed-cycle protocol might be extended to this setting, and then apply this to obtain efficient secret sharing schemes for access structures with unauthorized sets described by hypergraphs.
More broadly, we can revisit the boundary between efficient and inefficient access structures in light of the signed-cycle CDS protocol. 
Another related setting is the private simultaneous message (PSM) model \cite{feige1994minimal,ishai1997private}. 
PSM protocols are known to imply CDS protocols, so obtaining good PSM upper bounds would be a stronger result than that obtained here. 

Going even further, we can ask if general non-local quantum computations could have polynomial entanglement and/or communication upper bounds.
Indeed, the upper bound given here for $f$-routing resolves a tension raised earlier in the context of the connection between NLQC and quantum gravity \cite{may2019quantum, may2020holographic, may2022complexity, may2024non, SciPostPhys.16.1.024}. 
There, it was argued that polynomially complex quantum channels should have polynomial entanglement implementations in NLQC. 
For the restricted case of $f$-routing, this suggested functions in BQP should have entanglement efficient implementations, even while no such implementations were known.  
The signed-cycle CDS protocol resolves this tension in the restricted case of $f$-routing. 
In fact, it resolves it in an unexpectedly strong way, showing that all functions have efficient implementations, not just low complexity ones. 
This resolution gives some encouragement that progress on the tension between general NLQC and the expectation from quantum gravity may be possible. 

\vspace{0.2cm}
\noindent \textbf{Acknowledgements:} AM thanks Henry Yuen for sending him the initial AI output containing the described protocol, and Henry Yuen and Philip Verduyn Lunel for discussions of the result that improved the presentation.
Research at Perimeter Institute is supported in part by the Government of Canada through the Department of Innovation, Science and Economic Development and by the Province of Ontario through the Ministry of Colleges and Universities.

\bibliographystyle{unsrtnat}
\bibliography{biblio}

@article{may2022complexity,
  doi = {10.22331/q-2022-11-28-864},
  opt-url = {10.22331/q-2022-11-28-864},
  title = {Complexity and entanglement in non-local computation and holography},
  author = {May, Alex},
  journal = {{Quantum}},
  opt-issn = {2521-327X},
  publisher = {{Verein zur F{\"{o}}rderung des Open Access Publizierens in den Quantenwissenschaften}},
  volume = {6},
  pages = {864},
  opt-month = nov,
  year = {2022}
}

@article{gottesman2000theory,
  title={Theory of quantum secret sharing},
  author={Gottesman, Daniel},
  journal={Physical Review A},
  volume={61},
  number={4},
  pages={042311},
  year={2000},
  publisher={APS},
  doi={10.1103/PhysRevA.61.042311}
}

@misc{kent2006tagging,
  title={Tagging systems},
  author={Kent, Adrian P and Munro, William J and Spiller, Timothy P and Beausoleil, Raymond G},
  year={2006},
  month=jul # "~11",
  publisher={Google Patents},
  note={US Patent 7,075,438}
}

@inproceedings{buhrman2013garden,
  title={The garden-hose model},
  author={Buhrman, Harry and Fehr, Serge and Schaffner, Christian and Speelman, Florian},
  booktitle={Proceedings of the 4th conference on Innovations in Theoretical Computer Science (ITCS 2013)},
  pages={145--158},
  year={2013},
  doi={10.1145/2422436.2422455}
}

@article{may2020holographic,
  title={Holographic scattering requires a connected entanglement wedge},
  author={May, Alex and Penington, Geoff and Sorce, Jonathan},
  journal={Journal of High Energy Physics},
  volume={2020},
  number={8},
  pages={1--34},
  year={2020},
  publisher={Springer},
  doi={10.1007/JHEP08(2020)132}
}

@article{may2019quantum,
  title={Quantum tasks in holography},
  author={May, Alex},
  journal={Journal of High Energy Physics},
  volume={2019},
  number={10},
  pages={1--39},
  year={2019},
  publisher={Springer},
  doi={10.1007/JHEP10(2019)233}
}

@inproceedings{karchmer1993span,
  title={On span programs},
  author={Karchmer, Mauricio and Wigderson, Avi},
  booktitle={Proceedings of the Eighth Annual Structure in Complexity Theory Conference},
  pages={102--111},
  year={1993},
  organization={IEEE},
  doi={10.1109/SCT.1993.336536}
}

@article{junge2021geometry,
  title={Geometry of {B}anach Spaces: A New Route Towards Position Based Cryptography},
  author={Junge, Marius and Kubicki, Aleksander M. and Palazuelos, Carlos and P{\'e}rez-Garc{\'\i}a, David},
  journal={Communications in Mathematical Physics},
  volume={394},
  number={2},
  pages={625--678},
  year={2022},
  publisher={Springer},
  issn={1432-0916},
  doi={10.1007/s00220-022-04407-9}
}

@article{kent2011quantum,
  title={Quantum tagging: Authenticating location via quantum information and relativistic signaling constraints},
  author={Kent, Adrian and Munro, William J and Spiller, Timothy P},
  journal={Physical Review A},
  volume={84},
  number={1},
  pages={012326},
  year={2011},
  publisher={APS},
  doi={10.1103/PhysRevA.84.012326}
}

@article{buhrman2014position,
  title={Position-based quantum cryptography: Impossibility and constructions},
  author={Buhrman, Harry and Chandran, Nishanth and Fehr, Serge and Gelles, Ran and Goyal, Vipul and Ostrovsky, Rafail and Schaffner, Christian},
  journal={SIAM Journal on Computing},
  volume={43},
  number={1},
  pages={150--178},
  year={2014},
  publisher={SIAM},
  doi={10.1137/130913687}
}

@article{allerstorfer2023making,
  title={Making existing quantum position verification protocols secure against arbitrary transmission loss},
  author={Allerstorfer, Rene and Bluhm, Andreas and Buhrman, Harry and Christandl, Matthias and Escol{\`a}-Farr{\`a}s, Lloren{\c{c}} and Speelman, Florian and Verduyn Lunel, Philip},
  journal={Physical Review Letters},
  volume={135},
  number={26},
  pages={260801},
  year={2025},
  publisher={APS},
  doi = {10.1103/szwj-s7r6}
}

@article{allerstorfer2023relating,
  title={Relating non-local quantum computation to information theoretic cryptography},
  author={Allerstorfer, Rene and Buhrman, Harry and May, Alex and Speelman, Florian and Lunel, Philip Verduyn},
  journal={Quantum},
  volume={8},
  pages={1387},
  year={2024},
  publisher={Verein zur F{\"o}rderung des Open Access Publizierens in den Quantenwissenschaften},
  doi = {10.22331/q-2024-06-27-1387}
}

@article{may2026entanglement,
  title={Entanglement cost in non-local quantum computation},
  author={May, Alex},
  journal={arXiv preprint arXiv:2605.02840},
  year={2026},
  doi = {10.48550/arXiv.2605.02840}
}

@InProceedings{asadi2025rank,
  author =	{Asadi, Vahid R. and Culf, Eric and May, Alex},
  title =	{{Rank Lower Bounds on Non-Local Quantum Computation}},
  booktitle =	{16th Innovations in Theoretical Computer Science Conference (ITCS 2025)},
  pages =	{11:1--11:18},
  series =	{LIPIcs},
  ISSN =	{1868-8969},
  year =	{2025},
  volume =	{325},
  opt-address =	{Dagstuhl, Germany},
  URN =		{urn:nbn:de:0030-drops-226399},
  doi =		{10.4230/LIPIcs.ITCS.2025.11}
}

@article{asadi2025linear,
  title={Linear gate bounds against natural functions for position-verification},
  author={Asadi, Vahid and Cleve, Richard and Culf, Eric and May, Alex},
  journal={Quantum},
  volume={9},
  pages={1604},
  year={2025},
  publisher={Verein zur F{\"o}rderung des Open Access Publizierens in den Quantenwissenschaften},
  doi = {10.22331/q-2025-01-21-1604}
}

@article{bluhm2026complexity,
  title={A complexity theory for non-local quantum computation},
  author={Bluhm, Andreas and H{\"o}fer, Simon and May, Alex and Stasiuk, Mikka and Lunel, Philip Verduyn and Yuen, Henry},
  journal={Quantum},
  volume={10},
  pages={2152},
  year={2026},
  publisher={Verein zur F{\"o}rderung des Open Access Publizierens in den Quantenwissenschaften},
  doi = {10.22331/q-2026-07-01-2152}
}

@article{bluhm2026equivalence,
  title={Equivalence of non-local computation tasks beyond {C}lifford operations},
  author={Bluhm, Andreas and H{\"o}fer, Simon and May, Alex and Speelman, Florian and Lunel, Philip Verduyn},
  journal={arXiv preprint arXiv:2606.26354},
  year={2026},
  doi = {10.48550/arXiv.2606.26354}
}

@article{applebaum2021placing,
  title={Placing conditional disclosure of secrets in the communication complexity universe},
  author={Applebaum, Benny and Vasudevan, Prashant Nalini},
  journal={Journal of Cryptology},
  volume={34},
  number={2},
  pages={11},
  year={2021},
  publisher={Springer},
  doi = {10.1007/s00145-021-09376-1}
}

@article{asadi2025conditional,
  title={Conditional disclosure of secrets with quantum resources},
  author={Asadi, Vahid R and Kuroiwa, Kohdai and Leung, Debbie and May, Alex and Pasterski, Sabrina and Waddell, Chris},
  journal={Quantum},
  volume={9},
  pages={1885},
  year={2025},
  publisher={Verein zur F{\"o}rderung des Open Access Publizierens in den Quantenwissenschaften},
  doi={10.22331/q-2025-10-16-1885}
}

@article{moreno2026exponential,
  title = {Exponential lower bounds for low-degree strategies in position-based quantum cryptography},
  author = {Moreno-Cuadrado, Isabel M and P{\'e}rez-Garc{\'\i}a, David and Palazuelos, Carlos},
  journal = {arXiv preprint arXiv:2609.35592},
  year = {2026},
  doi={10.48550/arXiv.2609.35592}
}

@article{may2024non,
  title={Non-local computation and the black hole interior},
  author={May, Alex and Xu, Michelle},
  journal={Journal of High Energy Physics},
  volume={2024},
  number={2},
  pages={79},
  year={2024},
  publisher={Springer},
  doi={10.1007/JHEP02(2024)079}
}

@article{may2026quantum,
  title = {Quantum gate lower bounds for loss-tolerant position verification},
  author = {May, Alex and Lunel, Philip Verduyn},
  journal = {arXiv preprint arXiv:2608.16495},
  year = {2026},
  doi={10.48550/arXiv.2608.16495}
}

@article{bogner2026linear,
  title={Linear entanglement suffices for $f$-routing},
  author={Bogner, Kevin},
  journal={arXiv preprint arXiv:2611.30947},
  year={2026},
  doi={10.48550/arXiv.2611.30947}
}

@article{GERTNER2000592,
  title = {Protecting Data Privacy in Private Information Retrieval Schemes},
  journal = {Journal of Computer and System Sciences},
  volume = {60},
  number = {3},
  pages = {592-629},
  year = {2000},
  issn = {0022-0000},
  doi = {10.1006/jcss.1999.1689},
  url = {https://www.sciencedirect.com/science/article/pii/S0022000099916896},
  author = {Yael Gertner and Yuval Ishai and Eyal Kushilevitz and Tal Malkin},
}

@inproceedings{gay2015communication,
  title = {Communication complexity of conditional disclosure of secrets and attribute-based encryption},
  author = {Gay, Romain and Kerenidis, Iordanis and Wee, Hoeteck},
  booktitle = {Annual Cryptology Conference},
  pages = {485--502},
  year = {2015},
  organization = {Springer},
  doi = {10.1007/978-3-662-48000-7_24},
}

@inproceedings{liu2018towards,
  title={Towards breaking the exponential barrier for general secret sharing},
  author={Liu, Tianren and Vaikuntanathan, Vinod and Wee, Hoeteck},
  booktitle={Annual International Conference on the Theory and Applications of Cryptographic Techniques},
  pages={567--596},
  year={2018},
  organization={Springer},
  doi={10.1007/978-3-319-78381-9_21}
}

@inproceedings{liu2018breaking,
  title={Breaking the circuit-size barrier in secret sharing},
  author={Liu, Tianren and Vaikuntanathan, Vinod},
  booktitle={Proceedings of the 50th Annual ACM SIGACT Symposium on Theory of Computing},
  pages={699--708},
  year={2018},
  doi={10.1145/3188745.3188936}
}

@article{girish2025comparing,
  title={Comparing classical and quantum conditional disclosure of secrets},
  author={Girish, Uma and May, Alex and Orshansky, Leo and Waddell, Chris},
  journal={Quantum},
  volume={10},
  pages={2049},
  year={2026},
  publisher={Verein zur F{\"o}rderung des Open Access Publizierens in den Quantenwissenschaften},
  doi={10.22331/q-2026-04-01-2049}
}

@inproceedings{liu2017conditional,
  title = {Conditional disclosure of secrets via non-linear reconstruction},
  author = {Liu, Tianren and Vaikuntanathan, Vinod and Wee, Hoeteck},
  booktitle = {Annual International Cryptology Conference},
  pages = {758--790},
  year = {2017},
  organization = {Springer},
  doi={10.1007/978-3-319-63688-7_25}
}

@article{anshu2017quantum,
  title = {Quantum Communication Using Coherent Rejection Sampling},
  author = {Anshu, Anurag and Devabathini, Vamsi Krishna and Jain, Rahul},
  journal = {Phys. Rev. Lett.},
  volume = {119},
  issue = {12},
  pages = {120506},
  numpages = {5},
  year = {2017},
  month = {Sep},
  publisher = {American Physical Society},
  doi = {10.1103/PhysRevLett.119.120506},
  url = {https://link.aps.org/doi/10.1103/PhysRevLett.119.120506}
}

@misc{hexagon:2612.00223v1,
  title={Efficient quantum conditional disclosure of secrets for every function},
  key={hexagon:2612.00223v1},
  howpublished={Hexagon preprint hexagon:2612.00223v1},
  year={2026},
  note={Contributors: Alex May},
  url={https://hexagonmath.org/2612.00223v1}
}

@inproceedings{beimel2014cryptographic,
  title={On the cryptographic complexity of the worst functions},
  author={Beimel, Amos and Ishai, Yuval and Kumaresan, Ranjit and Kushilevitz, Eyal},
  booktitle={Theory of Cryptography Conference},
  pages={317--342},
  year={2014},
  organization={Springer},
  doi={10.1007/978-3-642-54242-8_14}
}

@inproceedings{sun1997secret,
  title={Secret sharing in graph-based prohibited structures},
  author={Sun, Hung-Min and Shieh, Shiuh-Pyng},
  booktitle={Proceedings of INFOCOM'97},
  volume={2},
  pages={718--724},
  year={1997},
  organization={IEEE},
  doi={10.1109/INFCOM.1997.644525}
}

@article{csirmaz1997size,
  title={The size of a share must be large},
  author={Csirmaz, L{\'a}szl{\'o}},
  journal={Journal of cryptology},
  volume={10},
  number={4},
  pages={223--231},
  year={1997},
  publisher={Springer},
  doi={10.1007/s001459900029}
}

@article{sarvepalli2011bounds,
  title={Bounds on the information rate of quantum-secret-sharing schemes},
  author={Sarvepalli, Pradeep},
  journal={Physical Review A},
  volume={83},
  number={4},
  pages={042324},
  year={2011},
  publisher={APS},
  doi={10.1103/PhysRevA.83.042324}
}

@inproceedings{applebaum2021upslices,
  title={Upslices, downslices, and secret-sharing with complexity of $1.5^n$},
  author={Applebaum, Benny and Nir, Oded},
  booktitle={Annual International Cryptology Conference},
  pages={627--655},
  year={2021},
  organization={Springer},
  doi={10.1007/978-3-030-84252-9_21}
}

@article{beimel2021linear,
  title={Linear secret-sharing schemes for forbidden graph access structures},
  author={Beimel, Amos and Farr{\`a}s, Oriol and Mintz, Yuval and Peter, Naty},
  journal={IEEE Transactions on Information Theory},
  volume={68},
  number={3},
  pages={2083--2100},
  year={2021},
  publisher={IEEE},
  doi={10.1109/TIT.2021.3132917}
}

@misc{hexagon:2612.00364v1,
  title={Perfect $f$-routing with polynomial entanglement and communication},
  key={hexagon:2612.00364v1},
  howpublished={Hexagon preprint hexagon:2612.00364v1},
  year={2026},
  note={Contributors: Dmitry Grinko},
  url={https://hexagonmath.org/2612.00364v1}
}

@inproceedings{ishai1997private,
  title={Private simultaneous messages protocols with applications},
  author={Ishai, Yuval and Kushilevitz, Eyal},
  booktitle={Proceedings of the Fifth Israeli Symposium on Theory of Computing and Systems},
  pages={174--183},
  year={1997},
  organization={IEEE},
  doi={10.1109/ISTCS.1997.595170}
}

@inproceedings{feige1994minimal,
  title={A minimal model for secure computation},
  author={Feige, Uri and Kilian, Joe and Naor, Moni},
  booktitle={Proceedings of the twenty-sixth annual ACM symposium on Theory of computing},
  pages={554--563},
  year={1994},
  doi={10.1145/195058.195408}
}

@article{renard2026computational,
  title={Computational Bounds for $f$-Routing},
  author={Renard, Oren and Spooner, Nicholas},
  journal={arXiv preprint arXiv:2609.40278},
  year={2026},
  doi={10.48550/arXiv.2609.40278}
}

@article{chor1998private,
  title={Private information retrieval},
  author={Chor, Benny and Kushilevitz, Eyal and Goldreich, Oded and Sudan, Madhu},
  journal={Journal of the ACM (JACM)},
  volume={45},
  number={6},
  pages={965--981},
  year={1998},
  publisher={ACM, New York, NY, USA},
  doi={10.1145/293347.293350}
}

@article{smith2000quantum,
  title={Quantum secret sharing for general access structures},
  author={Smith, Adam D},
  journal={arXiv preprint quant-ph/0001087},
  year={2000},
  doi={10.48550/arXiv.quant-ph/0001087}
}

@article{ito1989secret,
  title={Secret sharing scheme realizing general access structure},
  author={Ito, Mitsuru and Saito, Akira and Nishizeki, Takao},
  journal={Electronics and Communications in Japan (Part III: Fundamental Electronic Science)},
  volume={72},
  number={9},
  pages={56--64},
  year={1989},
  publisher={Wiley Online Library},
  doi={10.1002/ecjc.4430720906}
}

@article{bogner2026robust,
  title = {Robust logarithmic entanglement lower bound for $f$-routing},
  author = {Bogner, Kevin},
  journal = {arXiv preprint arXiv:2608.05775},
  year = {2026},
  doi={10.48550/arXiv.2608.05775}
}

@article{hasegawa2026new,
  title={New lower bounds for {CDS} and $f$-routing},
  author={Hasegawa, Atsuya and Mataraarachchi, Ranitha},
  journal={arXiv preprint arXiv:2609.24291},
  year={2026},
  doi={10.48550/arXiv.2609.24291}
}

@misc{cryptoeprint:2026/2208,
      author = {Marshall Ball},
      title = {A Note on {CDS} for Random Functions},
      howpublished = {Cryptology {ePrint} Archive, Paper 2026/2208},
      year = {2026},
      url = {https://eprint.iacr.org/2026/2208}
}

@article{SciPostPhys.16.1.024,
	title = {Constraints on physical computers in holographic spacetimes},
	pages = {024},
	author = {Kubicki, Aleksander M. and May, Alex and P{\'e}rez-Garc{\'\i}a, David},
	journal = {SciPost Phys.},
	volume = {16},
	year = {2024},
	publisher = {SciPost},
	doi = {10.21468/SciPostPhys.16.1.024},
	url = {https://scipost.org/10.21468/SciPostPhys.16.1.024}
}

@article{cree2023code,
  author = {Cree, Joy and May, Alex},
  title = {Code-routing: a new attack on position verification},
  journal = {Quantum},
  year = {2023},
  volume = {7},
  pages = {1079},
  publisher = {Verein zur F{\"o}rderung des Open Access Publizierens in den Quantenwissenschaften},
  doi = {10.22331/q-2023-08-09-1079},
}

\end{document}